\documentclass[fleqn,usenatbib]{mnras}
\usepackage{newtxtext,newtxmath}
\usepackage{soul}
\usepackage{newtxtext,newtxmath}

\usepackage[T1]{fontenc}

\usepackage{lineno} 
\usepackage[normalem]{ulem} 
\usepackage{tikz} 

\DeclareRobustCommand{\VAN}[3]{#2}
\let\VANthebibliography\thebibliography
\def\thebibliography{\DeclareRobustCommand{\VAN}[3]{##3}\VANthebibliography}

\usepackage{graphicx}	
\usepackage{amsmath}	

\usepackage{amssymb}	
\usepackage{ragged2e} 

\title[M82 Outflow Density Gradient]{Wide-Field Radial Density Gradient of the M82 Outflow}

\author[R. Verna et al.]{Resherle Verna,$^{1}$\thanks{E-mail: resherle.verna@austin.utexas.edu }
Briana Indahl,$^{2}$
John Chisholm,$^{1}$
Deanne Fisher,$^{3}$
Gary J. Hill,$^{4,1}$
Greg Zeimann,$^{5}$\newauthor
Niv Drory,$^{4}$
Evan E. Schneider,$^{6}$
Sophia R. Flury,$^{7}$
Magdalena J. Hamel-Bravo$^{3}$\\
$^{1}$Department of Astronomy, The University of Texas, Austin, TX 78712, USA\\
$^{2}$Laboratory for Atmospheric and Space Physics, University of Colorado, Boulder, CO 80303, USA\\
$^{3}$Centre for Astrophysics and Supercomputing, Swinburne University of Technology, Hawthorn, Victoria 3122, Australia\\
$^{4}$McDonald Observatory, The University of Texas at Austin, Austin, TX 78712, USA \\
$^{5}$Hobby-Eberly Telescope, University of Texas, Austin, Austin, TX, 78712, USA\\
$^{6}$Department of Physics and Astronomy, University of Pittsburgh, Pittsburgh, PA 15260, USA\\
$^{7}$Institute for Astronomy, University of Edinburgh, Royal Observatory, Edinburgh EH9 3HJ, UK\\
}

\date{Accepted XXX. Received YYY; in original form ZZZ}

\pubyear{\the\year{}}

\begin{document}
\label{firstpage}
\pagerange{\pageref{firstpage}--\pageref{lastpage}}
\maketitle

\begin{abstract}
Galactic outflows play a critical role in galaxy evolution by regulating star formation and redistributing mass, metals, and energy into the circumgalactic medium. However, their inherently multi-phase nature and large spatial extent make them challenging to quantify observationally, as no single tracer or technique can capture the full complexity of these systems. In this work, we present initial results from 27 nights of observations with the George and Cynthia Mitchell Spectrograph on the 2.7 m Harlan J. Smith Telescope at McDonald Observatory, aimed at characterizing the spatial extent of the northern outflow in M82. Using the spatially resolved [\ion{S}{ii}]~$\lambda\lambda$6717, 6731 emission lines, we infer electron densities that deviate from a simple power-law decline: densities decrease smoothly within the inner radii but rise again at a radius of $\sim$1.7 kpc. A two-dimensional comparison with the H$\alpha$ morphology further shows that the low-density regions are spatially located within the brightest H$\alpha$ emission of the wind, indicating that the outflow is organized not only by height above the disk but also azimuthally. From these densities and the extinction-corrected H$\alpha$ emission, we estimate the warm-ionized gas mass and an approximate mass outflow rate profile on the order of a few to $\sim$10~M$_\odot$~yr$^{-1}$, while emphasizing that the absolute normalization is highly uncertain because of the large extinction corrections. Overall, these results extend spatially resolved density measurements farther into the M82 wind and provide new constraints on the structure of its warm ionized phase.
\end{abstract}




\section{Introduction}
\label{sec:intro}

Pristine gas from the intergalactic medium often flows into galaxies and undergoes several transformations, which are key to the evolution of galaxies and the enrichment of their gas with metals. Once in galaxies, accreted gas can collapse due to the influence of gravity to form dense molecular clouds in which new stars are born. Massive stars shine light, drive stellar winds, explode as supernovae, and inject energy and momentum into their environments, accelerating gas out of galaxies known as outflows \citep{1986_dekel_silk,Hernquist_et_al_2003, Hopkins_2014}. For multiple decades, galaxy formation and evolution models place stellar feedback as one of the most important physical processes that regulates the growth of both massive and low mass galaxies \citep{2003_Springel, 2008_Oppenheimer, Hopkins_2014, 2019_Nelson_et_al.}. Without stellar feedback, gas would collapse too quickly, forming too many stars in a short period of time \citep{1991_Katz}. By removing freshly synthesized gas from star-forming regions, stellar feedback helps set the shape of the mass-metallicity relation \citep{1980_Tinsley,2004_Tremonti_et_al., 2010_Mannucci_et_al., 2013_Lilly_et_al., 2018_chisholm, 2024_hamel}, $M_\ast$/$M_{\rm halo}$ relation \citep{2010_Moster, 2010_Behroozi}, UV luminosity function \citep{2004_Silk}, and mass-luminosity relation \citep{Tully_Fisher_1977, Faber_Jackson_1976, Murrary_et_al_2005}. Therefore, outflows play an important role in the theory of galaxy evolution \citep{2014_SAMUI}.

Galactic outflows are complex multi-scale and multi-phase structures that have proven challenging to fully characterize observationally \citep{2000_Heckman, 2005_Veilleux, 2016_Thompson, 2020_Veilleux_et_al, 2022_fielding,  Thompson_Heckman_2024}. Measurement of how much gas is ejected from galaxies ($\dot{M}_{\rm out}$) and at what velocities (v$_{\rm out}$) is crucial to constrain how effective outflows regulate star formation and establishing empirical trends of host galaxy properties \citep{1980_Tinsley, 2013_Lilly_et_al., Schaye_2014, Hopkins_2014, 2018_chisholm}. A common assumption in simulations is that outflow properties scale with galaxy properties, such as stellar mass and star formation rates \citep{2008_Oppenheimer, 2010_oppenheimer, Schaye_2014, 2019_Nelson_et_al.}. These relations are usually input into cosmological simulations to describe how outflows impact different types of galaxies because it is difficult to model the multi-phase and multi-scale structure of warm outflowing  gas \citep{Hopkins_2014, 2018_Schneider, 2022_fielding, 2023_Hopkins}. Accurately modeling the warm gas phase flowing out of galaxies requires simultaneously modeling on small (star cluster sizes) and large (entire galaxy sizes), while also modeling the interactions of cold gas with the hot phase \citep{2020_Gronke}. Theory typically finds that the high-ionization phase usually dominates the energy of the outflow \citep{1985_Chevalier_&_Clegg}, while the cold molecular phase typically dominates the mass of the outflow \citep{2015_leroy}.  The momentum and mass outflow rate are frequently dominated by the warm ionized ($T \approx 10^{4} K$) or cold molecular gas phases, which carry substantial mass despite their lower characteristic velocities. Therefore, it is crucial for simulations to match all outflow phases and their interactions, across all scales, which can be computationally expensive.

Several methods, such as absorption line spectroscopy \citep{1990_heckman, 2000_Heckman, 2005_martin, 2005_rupke, 2009_weiner, 2010_chen, 2012_erb, 2014_rubin, 2015_heckman, 2015_Chisholm, 2017_chisholm, 2022_xu}, broad emission lines \citep{1990_heckman, 2014_arribas, 2019_davies,2022_reichardt, Flury_2023, Flury_2025, 2025_saldana}, cold molecular emission lines \citep{2014_cicone, 2015_leroy, 2019_fluetsch}, and X-ray emission \citep{2000_Strickland, 2004_Strickland_et_al, 2009_Strickland_&_Heckman}, are used to observationally estimate  outflow properties. Each measures the velocity and the amount of gas leaving galaxies with different assumptions. X-rays directly probe  the hottest outflow ejecta \citep{2000_Strickland,2008_Strickland}, but current X-ray telescopes can only detect diffuse X-ray emission from the nearest starburst galaxies. 

UV absorption lines are much more sensitive to diffuse gas because column density scales linearly with gas volume density. However, the geometry (e.g. radial extent, opening angle, and shape) of absorbing material means that we can only measure spatially integrated properties such as column density and outflow velocities \citep{2000_Heckman}. In addition, absorption-line measurements are inherently line-of-sight dependent, such that even powerful outflows may be missed entirely if the absorbing material is not aligned with the observer’s sightline. Despite this limitation, absorption-line spectroscopy provides a key advantage: it can directly probe the radial extent of outflowing gas along the line of sight without introducing degeneracies associated with assumed three-dimensional geometries or deprojection effects. 

Inferring the total mass in the galactic outflow requires an estimate of the the total area occupied by the absorbing gas. The literature has assumed a variety of different radial extents, including thin shells \citep[e.g., all of the gas at a single radius;][]{2005_rupke}, a fixed distance \citep[e.g., 5~kpc;][]{2005_martin}, some multiple of the starburst radius \citep[e.g.,][]{2015_heckman,2022_xu}, or using the ionization structure to infer the radial distribution \citep{2016_chisholm}. Moreover, the geometry of the outflow (e.g., spherical, biconical, or more complex structures) must be assumed in order to determine the total emitting area and hence the mass and energetics.

While many studies adopt simplified geometries—most commonly a biconical outflow with an opening angle exceeding $\sim$140$^\circ$ \citep{2014_rubin, Veuilleux_Shopbell_Miller_2001}—more flexible forward-modeling approaches have also been developed. These include analytic and radiative transfer frameworks that constrain geometry directly from emission-line profiles and spatial structure \citep[e.g.,][]{1990_Zheng, 2018_Carr, 2018_Luminari, Flury_2025}. Even in these cases, however, assumptions about the large-scale geometry and symmetry of the flow remain necessary. These geometrical choices are typically motivated by observations of local star-forming galaxies \citep{1990_heckman}, yet the specific assumptions adopted in individual studies can significantly affect the inferred outflow masses, mass outflow rates, and energetics.

Robustly inferring the outflow geometry is key to understanding the outflow properties. Optical emission lines benefit from the possibility of spatially resolving the outflowing gas with integral field spectrographs (IFS). This allows direct estimation of the outflowing geometry of local starburst galaxies to infer the outflow geometries. Edge-on starbursts provide the unique opportunity to spatially map the full radial extent and spatial distribution of the outflow. Since optical emission lines scale with the square of the gas density, IFS observations naturally emphasize the densest components of the warm ionized phase, highlighting the material most closely linked to the launch region \citep{2025_xu}.

Over the past two decades, IFS have emerged as an ideal tool for detecting emission of diffuse gas as a function of spatial area in an outflow, making it possible to capture both small and large scale details \citep{1998_shopbell, 2009_westmoquette, 2011_westmoqutte, 2019_davies, 2022_reichardt, 2025_reichardt}. The George and Cynthia Mitchell Spectrograph (GCMS, also known as VIRUS-P, \citealt{2008a_Hill_et_al}), was designed to conduct large area surveys in search for emission line galaxies \citep{Adams_2011,Blanc_2011}. GCMS has one of the largest FOV of any existing IFS instrument \citep[2.89 arcmin$^{2}$ compared to 1 arcmin$^{2}$ for MUSE on the VLT;][]{2010_bacon}. The wide field is afforded by 246  4.2 arcsecond diameter fibers. These large fibers trade spatial resolution for the ability to efficiently detect low surface brightness emission. As a result, GCMS is well-suited to map outflows in nearby galaxies with extents of many arcminutes.

M82 is a classic starburst galaxy with prominent outflows in the nearby universe \citep{1963_Lynds_Sandage}. With its nearby ($\sim$3.6 Mpc away) edge-on orientation ($\sim 80^\circ$), it is the ideal system to study spatially-extended outflowing gas from a starburst galaxy. The close proximity means that even with the large GCMS fibers, the outflow can be probed on small spatial scales ($\sim 70$~pc). Using observations obtained with GCMS, we aim to quantify the amount of mass ejected from the northern outflow of  M82 by observing the density-sensitive [SII]$\lambda\lambda$6717, 6731 doublet and the strong Balmer emission lines. These estimates help to reveal the geometry of the outflowing mass. 

The paper is organized as follows: In Section \ref{sec:observations}, we describe the observations and data acquisition. Section \ref{sec:data_reduction} outlines our multi-step data reduction pipeline. In Section \ref{sec:analysis}, we detail the methods used to derive key properties, including the electron density, total mass in the outflow, and mass outflow rates. Section \ref{sec:results} presents our results, extending measurements of outflow properties to larger radii than previously reported. In Section \ref{sec:discussion}, we compare our findings with past observations and simulations of M82’s outflow and examine the influence of our dust extinction correction on the inferred mass estimates.

\section{Observations}
\label{sec:observations}

\begin{figure*}
\centering
\includegraphics[width=1.0\textwidth]{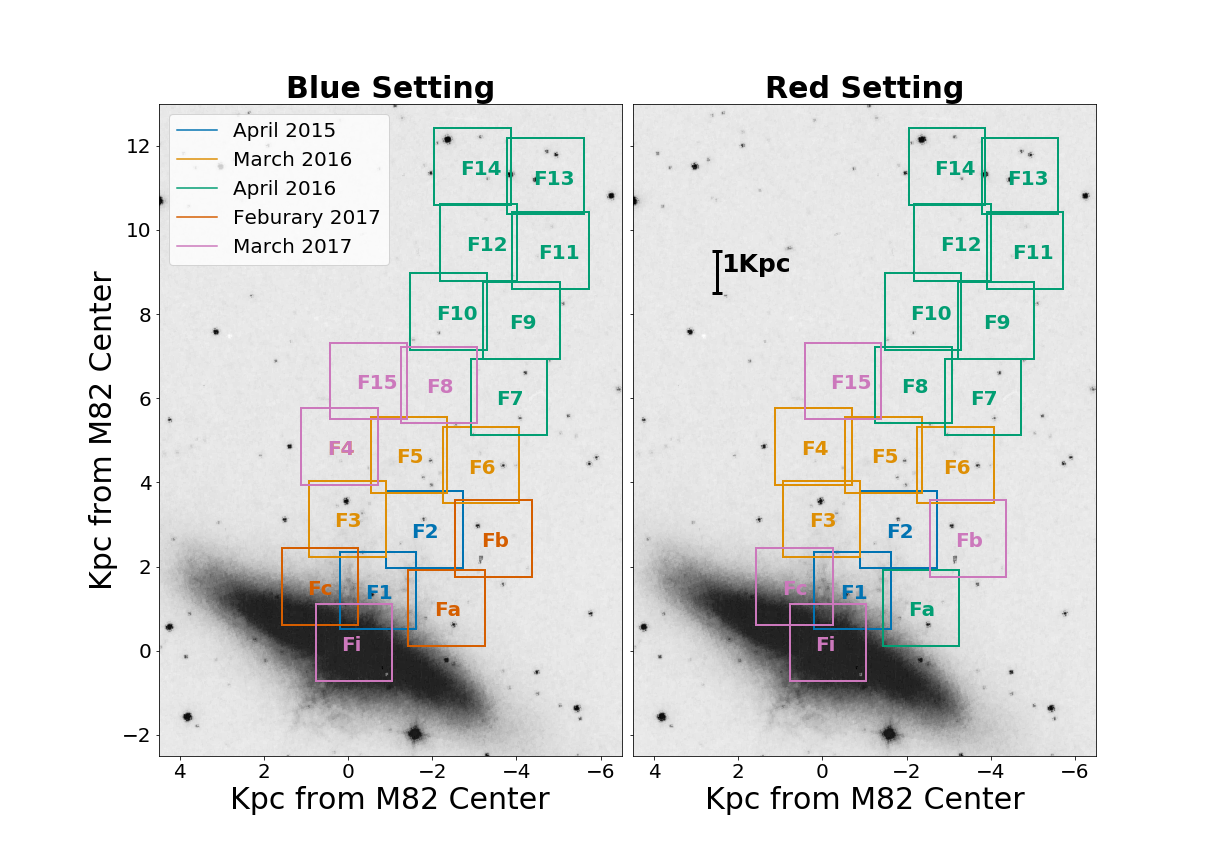}
\caption[Dither pattern one GCMS field in the M82 observations]{The 19 observational fields obtained over 27 nights with GCMS above the disk of M82, with both the x- and y-axes representing distance from the galactic center. The fields are overplotted on a grayscale image of M82. The left panel shows fields observed with the blue setting (3500–5740 \AA), while the right panel shows fields observed with the red setting (4610–6850 \AA). Each field is labeled with a unique identifier and color-coded according to the night on which the observations were taken.}
\label{fig:field_outline}
\end{figure*}

Observations of the northern outflow from M82 were obtained using GCMS, located on the 2.7 meter Harlan J. Smith Telescope at McDonald Observatory. GCMS is a large field (1.7 arcmin x 1.7 arcmin FOV) integral field unit spectrograph with 246 fibers, each with a 4.2 arcseconds diameter on the sky (78 pc at the distance of M82). We observed with the lowest resolution grating (VP1; with a resolution of 5.3 \AA ~($\sim$236.7 km/s)), enabling us to observe all emission lines of interest with two grating settings. As highlighted in Figure \ref{fig:field_outline}, our observations contain 19 individual GCMS pointings of M82’s northern outflow, starting from the center of the disk and extending out about 12 kpc perpendicular of the disk to  the H$\alpha$ cap. Each field was observed using two wavelength settings (blue: 3500-5740 \AA\ and red: 4610-6850 \AA),  covering an expansive suite of restframe optical emission features. 

\begin{figure}
\centering
\includegraphics[width=.5\textwidth]{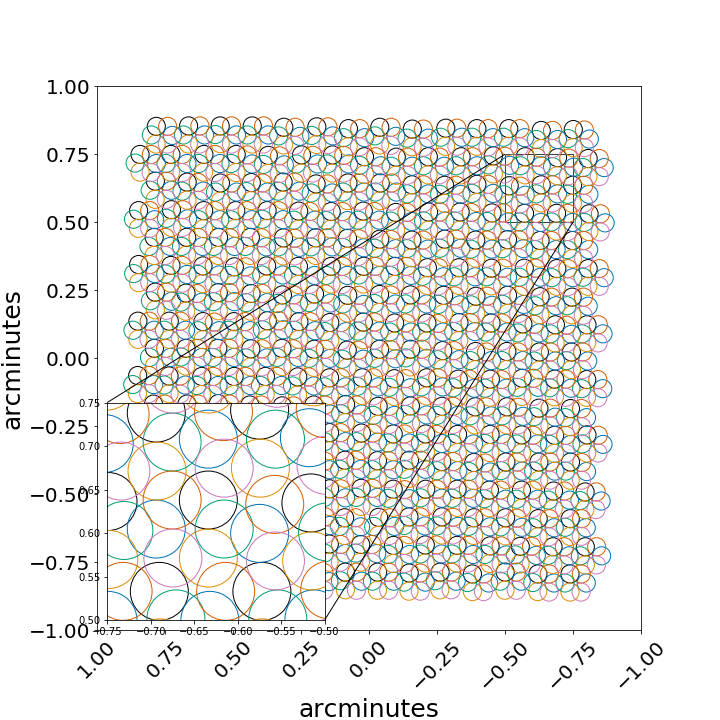}
\caption[Dither pattern one GCMS field in the M82 observations]{Example of the six-point dither pattern used for one of the 19 GCMS observational fields targeting the northern outflow of M82. Each colored circle represents a different dither position, with the first dither shown in black. The dithering strategy offsets the field of view between exposures to improve spatial sampling and fill in gaps between fibers in the integral field unit (IFU) array. Together, the six dithers produce a nearly continuous coverage of the field.}
\label{fig:m82_dithers}
\end{figure}

Additionally, each field has 6 dithers associated with them to fill in fiber gaps to provide contiguous spatial coverage and increase the signal-to-noise (S/N), leading to a final resolution of 4.6 arcseconds. Figure \ref{fig:m82_dithers} illustrates the six dither pattern used for observations of a single field. The first dither is shown in black and the next 5 dithers are shown in different colors to illustrate the circular dither pattern. Each dither was exposed for 10 to 20 minutes depending on the distance from the disk (bright apertures near the disk had the shorter exposure times). These observations were taken over the course of 27 nights in April 2015, March 2016, April 2016, February 2017, and March 2017, as indicated on Figure \ref{fig:field_outline}. 

Given the large spatial extent of the M82 outflow emission and the absence of line-free regions within the IFU fields, we used separate non-dithered sky frames for sky subtraction, with exposure times matched to the science observations. Each night several \citet{1990AJ.....99.1621O} spectroscopic standard stars were observed at similar airmasses as the M82 observations. The observations of these stars also consisted of 6 dithers, each with exposure times of about 2-3 minutes. We monitored bright stars in the guider frames to estimate the transparency throughout the night. The seeing was always better than the 4.2 arcsecond fiber diameter, such that the fiber size was always the limiting spatial resolution. We used HgCd and NeCd arc lamps for the wavelength calibration of the blue and red configurations, respectively. We flat-fielded the data with a combination of dome and sky flats.

\section{Data Reduction}
\label{sec:data_reduction}

We use a reduction pipeline called \textsc{cure} to process the GCMS data, including extraction, sky subtraction, and relative flux calibration \citep{2014_Snigula_et_al}. The pipeline produces a wavelength- and flux-calibrated data product that is then assembled into a data cube, providing one spectrum at each two-dimensional spatial position. 

\subsection{Image Processing and Fiber Extraction }
We reduce the GCMS data with \textsc{cure}, a C++ software package developed to reduce data from the instruments VIRUS and GCMS \citep{Adams_2011,Blanc_2011,Blanc_2013}. We subtract the overscan from each science and calibration frame, and subtract a master bias frame  from a combination of all biases in a given night. We then remove cosmic rays using the L.A. Cosmic algorithm, \texttt{cosmics.py} \citep{2001PASP..113.1420V}. The arcs and flats are weighted by their exposure and combined into master frames through Cure's \texttt{meanfits}. Using the master flats and arcs, Cure's \texttt{deformer} function locates the fibers in detector coordinates and creates a wavelength solution for each fiber by fitting a distortion solution. In the extraction, flat fielding is performed to account for pixel-to-pixel variation. 

\subsection{Sky Subtraction}
\label{sec:sky_subtraction}

We employ Cure's \texttt{subtractsky} function to perform the sky subtraction. The M82 outflow is large on the sky, so every science fiber is assumed to have emission from the galaxy.  Since we do not want to subtract emission from the outflow, after each dither position we observed a single sky frame with an exposure time equal to a single science exposure with the field separated by one degree on the sky at a similar airmass as M82. All fiber spectra were extracted into a 1-D spectra resampled onto a uniform wavelength grid using Cure's \texttt{fiberextract}. This function creates a master sky frame by averaging over adjacent fibers on the sky to account for spatially varying sky across the detector. This effectively means that each position on the sky has its own defined master sky frame. We then subtracted the master sky-frame from the individual science frames to create a sky subtracted science frame. 
\subsection{Relative Flux Calibration}
\label{sec:rel_flux_calibration}

We perform the relative flux calibration using standard star observations from \citet{1990AJ.....99.1621O}, taken throughout each night. The spectra from all six dithers of each standard star are reduced and extracted using the same pipeline described in Section~\ref{sec:data_reduction}, with sky subtraction applied using fibers free of stellar flux. We integrated the entire light from all six dither positions using a Moffat profile. We determined the fraction of this total light in each fiber and accounted for fiber-to-fiber variations in the spectrum. 

A key step in the flux calibration process involved accounting for atmospheric differential refraction (ADR), which causes the apparent position of sources to shift with wavelength due to the Earth’s atmosphere refracting shorter wavelengths more strongly than longer ones. We modeled the ADR-induced shift at each wavelength step by finding the centroid of the flux at each wavelength position on the detector across each dither. The resulting ADR shift function was smoothed using a running sum over a $\pm$10-pixel window (corresponding to $\sim$25~\AA\ bins). This wavelength-dependent shift was used to adjust the point spread function (PSF) model accordingly. The derived stellar spectrum was then compared to the \citet{1990AJ.....99.1621O} standard, corrected for the atmospheric extinction curve at McDonald Observatory and the average airmass during the GCMS observation.

In addition to correcting ADR for flux calibration, we also applied an ADR correction to the spatial registration of our science observations. For each dither, the right ascension and declination of each fiber were corrected using the formalism from \citet{Filippenko_1982}. To compute these corrections, we used archived weather data (temperature, pressure, and relative humidity) from Mount Locke at the nearest 5-minute interval to the observations. When accounting for the ADR we used the parallactic angle to define the direction of the ADR shift. These shifts were applied to the RA and DEC of each fiber to ensure accurate alignment across emission line maps.

\section{Analysis}
\label{sec:analysis}

To determine the mass of M82’s northern outflow, we constructed electron density and flux maps from our GCMS observations. This process involved: (1) subtracting the stellar continuum from each of the $\sim$55,000 spectra, (2) fitting emission lines using a custom Bayesian code, (3) correcting for atmospheric differential refraction (ADR), (4) interpolating and combining data across dithers and fields, and (5) normalizing the fields to a common flux scale. Below, we describe each step.

\subsection{Stellar Population Fitting}
\label{sec:stellar_pop_fitting}
The emission from the galaxy, especially in the disk, contains both nebular emission and stellar continuum.  Stellar absorption can impact measured Balmer fluxes in regions when there is significant stellar continuum (e.g. Fi, and the inner portions of Fc, F1, Fa). A visual inspection of these regions finds only modest stellar absorption for the H-$\alpha$, likely because the H$\alpha$ emission equivalent widths are $>50-100$~\AA. These observed equivalent widths are significantly larger than the typical $1-5$~\AA\ absorption equivalent widths from young stellar populations \citep{Moustakas}. To correct for stellar absorption, particularly in H$\alpha$ and H$\beta$, we modeled the underlying stellar continuum. A high S/N spectrum was constructed by stacking spectra from field F1, which is in the outer thick disk of M82. Guided by the observations, we fit a second stellar population for F1 because the outer thick disk has a distinct, and older, stellar component from Fi. We masked the strong emission lines in the stacked spectrum and fit the underlying stellar continuum using \texttt{pPXF} \citep{ppxf}, restricting the template library to burst-like star formation histories and ages known to be present in M82, from very young starburst populations ($\lesssim 10$ Myr) to intermediate-age populations ($\sim 100$ Myr) (\citealt{Mayya2004,Mayya2006,Smith2007}).

For fields above the disk, we scaled the F1-based stellar continuum model to the median flux density of each spectrum and subtracted this scaled model prior to emission-line fitting. In the outflow fields (F3, F2, Fb, and above), the continuum is generally weak or undetected, and we verified in individual spectra that reasonable variations in the assumed continuum do not significantly affect the inferred outflow properties discussed below. Field i (Fi), however, samples the disk of M82 and exhibits a substantially stronger and redder stellar continuum associated with the starbursting disk population. Since the F1-based continuum model is not young and dusty enough to represent this field, we modeled Fi separately with \texttt{pPXF} by fitting the summed Fi spectrum and then scaling and subtracting that Fi-specific stellar continuum model from each individual spectrum in the field before measuring the emission lines. The right panel of Figure~\ref{fig:sample_apertures_spectra} highlights some of these continuum-subtracted spectra. In particular, regions A and B, near the disk, do not indicate systematic over-subtraction.

\subsection{Emission Line Fitting}
\label{sec:emission_line_fitting}
To extract emission-line properties across the outflow, we employed a custom Python-based Bayesian code to fit each spectrum. This fitting was performed after subtracting the scaled stellar continuum described in Section~\ref{sec:stellar_pop_fitting}. The spectral fits were carried out on individual 1-D spectra from individual fibers prior to constructing data cubes. In this sense, the fits are performed in the "fiber" frame and do not yet map directly onto contiguous spatial regions on the sky.

At large distances from the disk, many individual fibers have low  S/N in the faintest emission lines. Rather than applying a Voronoi binning scheme in the sky frame, we adopted a physically motivated co-adding approach in which spectra were combined within predefined spatial bins, yielding sufficient S/N while preserving an interpretable geometry for radial profiles and comparisons across fields. In practice, Voronoi tessellation in the lowest-S/N regions tended to produce irregular, highly elongated, or spatially disjoint bins that are difficult to interpret physically in the context of an outflow cone, and can mix regions with distinct outflow structures. We therefore do not employ Voronoi binning in this work.

We modeled the emission line features using Gaussian profiles within restricted wavelength windows centered on each line. For each fitting window, we simultaneously modeled the emission lines and a local linear continuum. All emission lines within a given window were constrained to share a common velocity centroid, parameterized by a single redshift $z$, and a common velocity dispersion $\sigma$, enforcing kinematic consistency while reducing the number of free parameters. In the blue channel, the [O\,\textsc{ii}]~$\lambda\lambda3726,3729$ doublet was modeled as two Gaussian components with fixed wavelength separation and independent amplitudes, but sharing the same $z$ and $\sigma$. The [O\,\textsc{iii}]~$\lambda\lambda4959,5007$ doublet was fit simultaneously with H$\beta$ using a three-component Gaussian model. The flux ratio of [O\,\textsc{iii}]~$\lambda5007/\lambda4959$ was fixed to 2.98, corresponding to the ratio of spontaneous emission (Einstein $A$) coefficients in the low-density limit \citep{Storey_Zeippen_2000}, while the H$\beta$ amplitude was allowed to vary independently. In the red channel, H$\alpha$ was fit simultaneously with the [N\,\textsc{ii}]~$\lambda\lambda6549,6583$ doublet using a three-component Gaussian model, again enforcing a shared velocity centroid and dispersion. The [N\,\textsc{ii}]~$\lambda6583/\lambda6549$ flux ratio was fixed to 2.5, consistent with the low-density limit set by atomic transition probabilities \citep{Osterbrock_Ferland_2006}. The [S\,\textsc{ii}]~$\lambda\lambda6717,6731$ doublet was modeled with two Gaussian components with independent amplitudes but shared kinematics, enabling direct measurements of the electron density from the line ratio.

The model included several free parameters for each emission line: redshift ($z$), velocity width ($\sigma$), and total line flux. These parameters were constrained during the fitting process using a log-likelihood function defined as $\ln \mathcal{L} = -\chi^2/2$, where $\chi^2$ quantifies the difference between the observed and modeled spectra under the assumption of normally distributed errors. The redshift was initialized at the systemic value of M82 ($z = 0.00067$) and bounded within $\pm 0.002$. The initial $\sigma$ was set to 2.3~\AA\ (105~km~s$^{-1}$ for H$\alpha$), matching the instrumental resolution of GCMS, with allowed variation between $-0.5$ and $+1.5$~\AA\ to accommodate potential line broadening. The line flux was bounded between $-10$ and $1000$ ($\times 10^{-17}\ \mathrm{erg\ s^{-1}\ cm^{-2}\ \AA^{-1}}$
) to allow for both emission and potential absorption or over-subtraction effects.


To sample the posterior distributions of the free parameters, we used the affine-invariant Markov Chain Monte Carlo (MCMC) ensemble sampler implemented in the \texttt{emcee} package \citep{2013PASP..125..306F}. We adopted flat priors for all model parameters within physically motivated bounds. Specifically, the velocity dispersion $\sigma$ was required to be positive and constrained to lie within a range consistent with the instrumental resolution, the emission line amplitudes were allowed to vary over a broad but finite range encompassing both weak and strong emission, and the redshift was restricted to values close to the systemic redshift of M82. For fits including a linear continuum, the continuum slope and intercept were likewise constrained within finite bounds to prevent unphysical solutions. Parameter combinations falling outside these bounds were assigned zero prior probability. The best-fit values were taken as the 50th percentile of the marginalized posterior distributions. One-sigma uncertainties were derived from the 16th and 84th percentiles of the posterior distributions. Integrated line fluxes and their associated uncertainties were computed analytically from the posterior samples. These flux measurements form the basis for the emission-line maps and diagnostic line ratios used in subsequent analyses.

\subsection{Field Interpolation}
\label{sec:M82_interp}
To map these emission line maps back into the sky frame, we interpolated the observations from each field onto a common spatial grid. This grid was defined by the maximum and minimum right ascension (RA) and declination (DEC) spanned by the 19 fields, forming a rectangular footprint over the outflow. We adopted a spaxel spacing of 2 arcseconds -- about half a fiber diameter -- to Nyquist sample the data. The grid spacing was defined as 2\arcsec in the RA direction and 2\arcsec × cos(DEC) in the DEC direction to account for the sky projection at different declinations. Each field consists of six dithered exposures, which were combined, in the fiber frame, before interpolation. 

To place the fiber-frame fluxes into spaxel space, we applied a custom Gaussian interpolation routine that conserves the total flux. In this approach, the flux from each fiber is distributed into a spaxel on the sky weighted by a Gaussian kernel with a standard deviation of 4", corresponding to the fiber diameter. We applied this smoothing routine to spectrally integrated flux maps for each emission line independently. An error map was also constructed by propagating the average of the upper and lower 1$\sigma$ uncertainties from the emission line fits. The result is a set of flux and error maps for each line, fully reconstructed in spaxel space.

\subsection{Field Normalization}
\label{sec:normalization}
To ensure consistency in the flux scale across fields, we applied two stages of normalization—first at the individual fiber level where we normalized all six dither positions into a single value for each field, and then between overlapping fields at the combined spaxel space. Dither normalization was necessary because the six dithers within each field were typically taken 10–20 minutes apart under varying sky conditions. We used the relative brightness of stars from the guider images to compute a temporal scaling factor for each dither, which we applied to the line fluxes prior to interpolation.

\begin{figure}
\centering
\includegraphics[width=.5\textwidth]{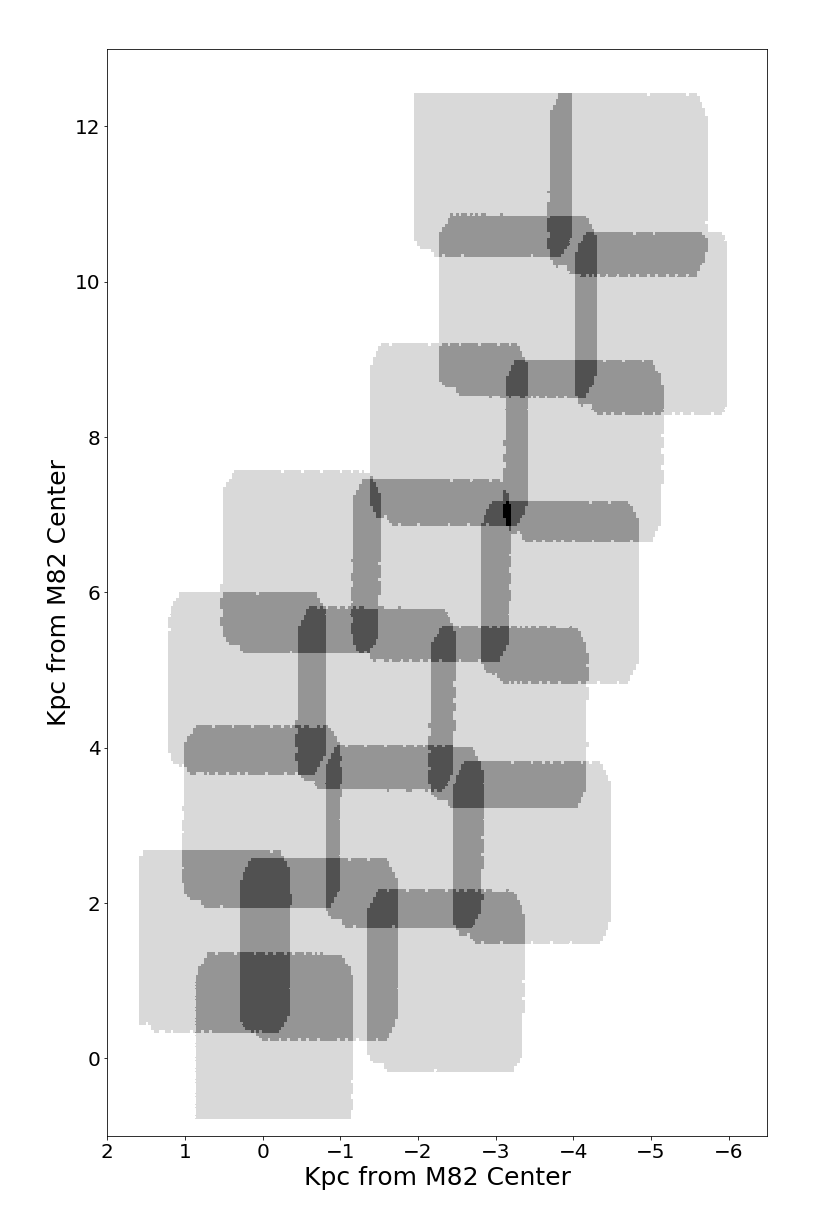}
\caption[Overlapping apertures used for field normalization]{Overlap map showing the 19 GCMS fields used in the M82 northern outflow survey. These shared apertures were used to normalize field fluxes in spaxel space.}
\label{fig:m82_overlap}
\end{figure}

After interpolating each field onto the shared grid, we performed field normalization using overlapping spaxel apertures between adjacent fields.  Figure~\ref{fig:m82_overlap} shows each individual field. We intentionally overlapped each field with at least one neighbor to ensure that we can normalize the full data set. For each pair of overlapping fields, we calculated the median flux within the shared spaxels and constructed a system of equations to solve for field-specific correction normalizations. We included all fields and formed a matrix of the 97 possible overlapping fields. We fixed the normalization of the first Fi by setting its coefficient to one, anchoring the system. Solving this matrix yielded a consistent flux scale across all spaxel-space emission line maps. We determined this spatial normalization for each emission-line map. 

\subsection{Emission Line Maps}
\label{sec:emission_line_maps}
\begin{figure*}
\centering
\includegraphics[width=.7\textwidth]{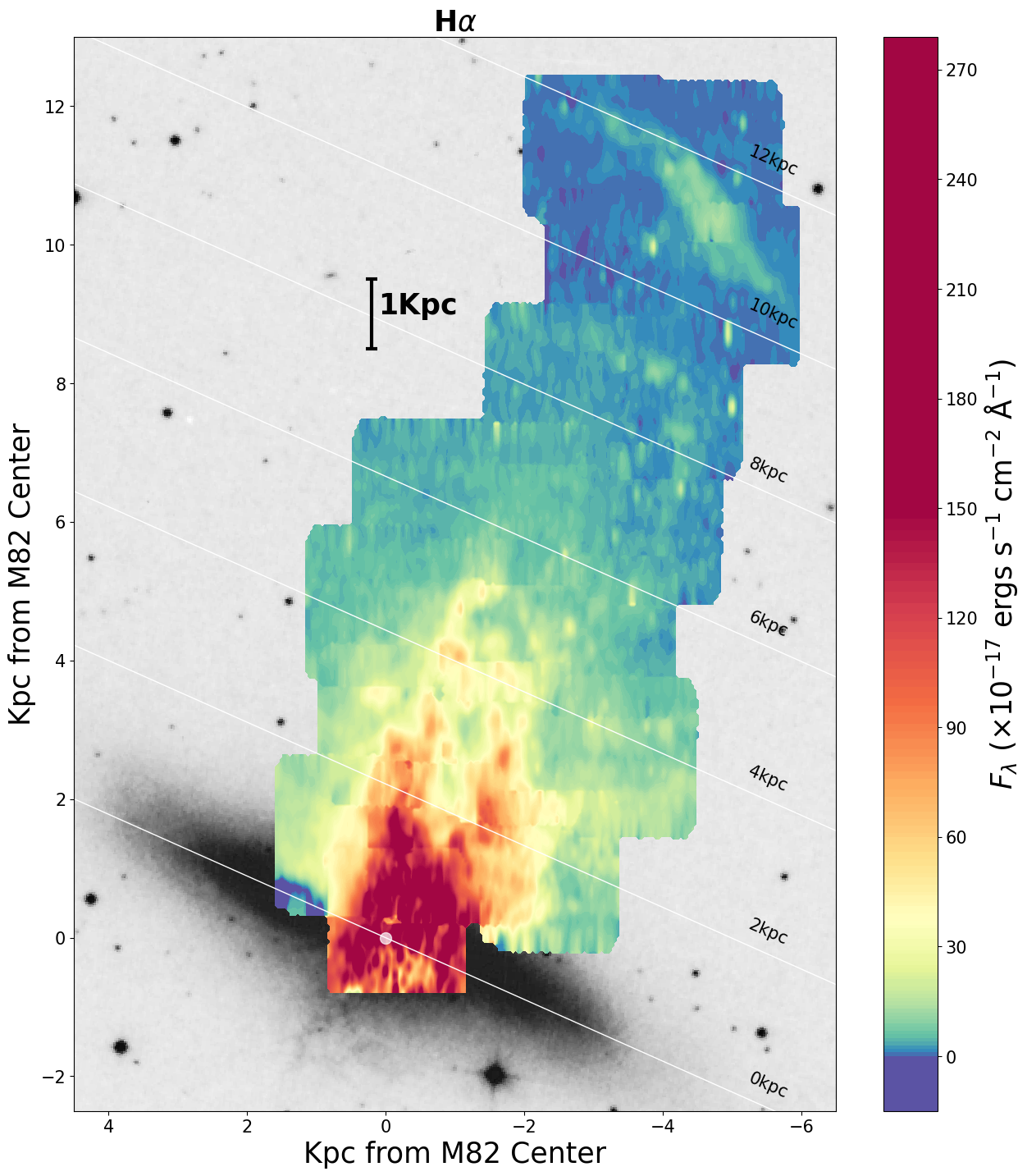}
\caption[Ha emission line map]{Normalized H$\alpha$ emission-line map of M82, derived from interpolated and normalized GCMS observations. The map traces warm ionized gas from the central disk out to the northern cap at a projected distance of $\sim$12 kpc.}
\label{fig:ha_map}
\end{figure*}

With all 19 fields interpolated and normalized onto a common spatial grid projected onto the sky coordinate system, we constructed emission-line maps for each of the major transitions detected in the GCMS spectra. These maps allow us to trace the morphology and spatial extent of ionized gas throughout the outflow. Figure~\ref{fig:ha_map} shows the resulting H$\alpha$ emission-line map overplotted on a grayscale image of M82. The high S/N near the disk reveals detailed filamentary structure, while the H$\alpha$-emitting outflow cone extends to heights of $\sim$7~kpc above the disk and is detectable out to $\sim$12~kpc in projection. Since these maps are derived from spectroscopic fits to individual spaxels rather than narrowband imaging, they provide access to a wide range of emission lines across a broad wavelength range at moderate spectral resolution. This enables the construction of spatially resolved diagnostic maps—such as electron density from the [S\,\textsc{ii}] doublet—that are not accessible with typical narrowband imaging, despite the latter often achieving greater surface-brightness sensitivity. In addition, each fitted emission line encodes kinematic information through its centroid and velocity dispersion, which will be explored in future work. In this paper, we focus on the spatial distribution and emission strength of the ionized gas across the outflow.

\begin{figure*}
\centering
\includegraphics[width=0.62\textwidth]{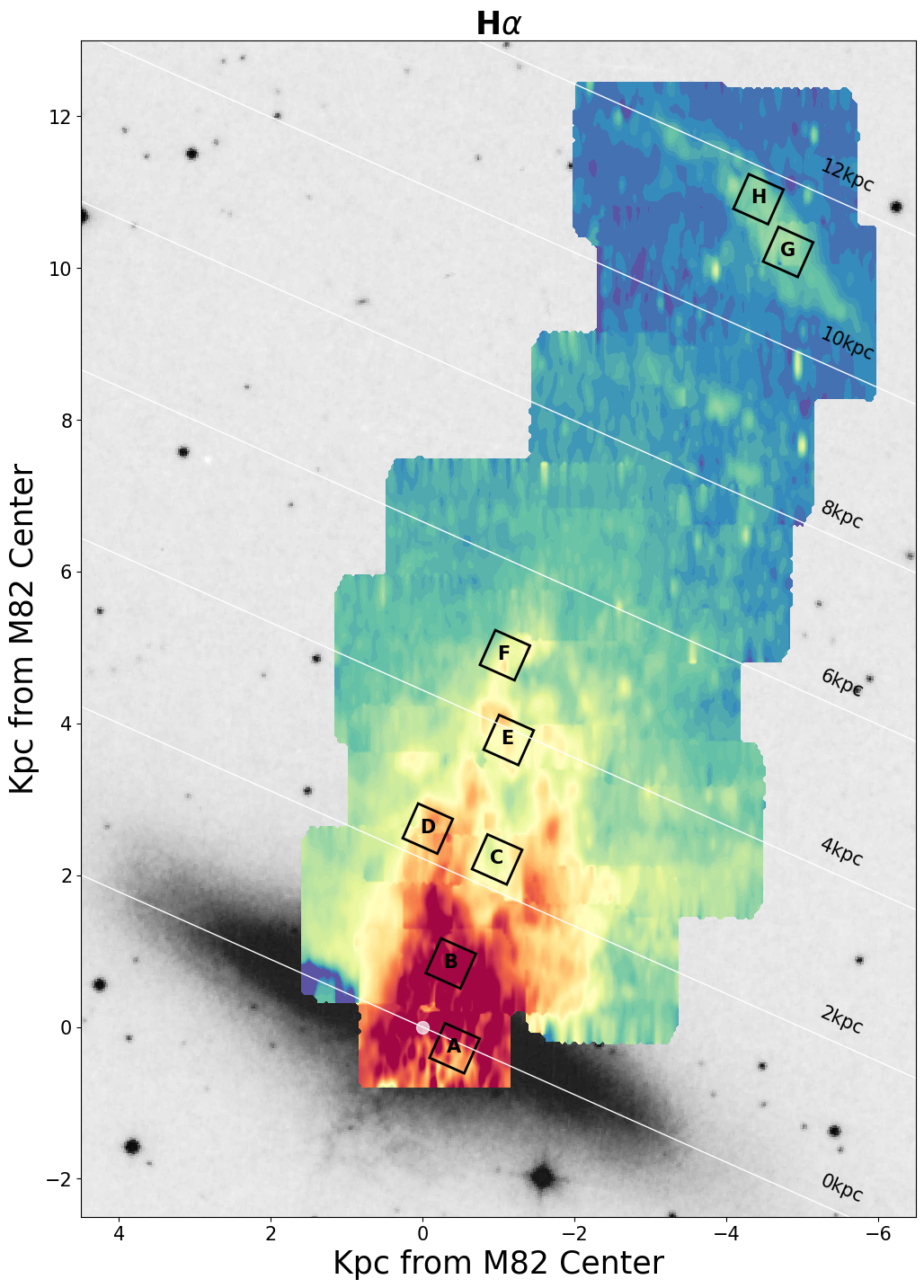}
\hfill
\includegraphics[width=0.34\textwidth]{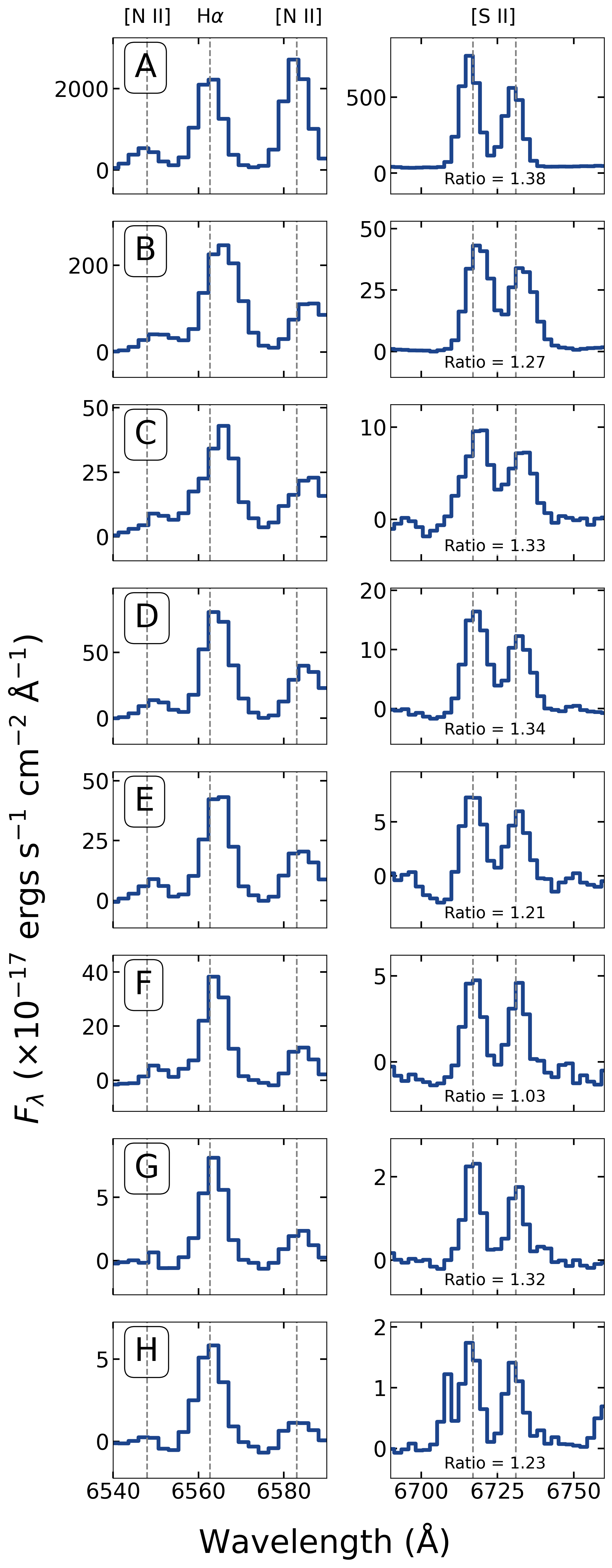}
\caption{Stacked spectra for regions A--H. The left-hand panels show the wavelength range containing [\ion{N}{ii}] $\lambda 6548$, H$\alpha$ $\lambda 6563$, and [\ion{N}{ii}] $\lambda 6583$, while the right-hand panels show the [\ion{S}{ii}] doublet region, including [\ion{S}{ii}] $\lambda 6717$ and [\ion{S}{ii}] $\lambda 6731$. The vertical dashed lines mark the rest-frame wavelengths of the labeled emission lines. Regions A and B sample the disk, C--F trace the outflow cone, and G and H correspond to the H$\alpha$ cap at a projected distance of $\sim$12 kpc. The [\ion{S}{ii}] peak ratio, $F(6717)/F(6731)$, is listed in each right-hand panel and indicates a wide variety of doublet ratios.}
\label{fig:sample_apertures_spectra}
\end{figure*}

To highlight specific apertures of interest within the map, we defined eight sampling apertures, each measuring 0.5 × 0.5 kpc in the frame of M82. These apertures span the disk (A and B), the arms of the outflow cone (C–F), and the northern H$\alpha$ cap (G and H) at $\sim$12 kpc. Figure~\ref{fig:sample_apertures_spectra} (left) marks the spatial positions of these apertures, while the right panel shows the corresponding stacked spectra. The prominent detection of H$\alpha$, [\ion{N}{ii}]$\lambda\lambda$6548, 6583, and [\ion{S}{ii}]$\lambda\lambda$6717, 6731 lines demonstrates that the [\ion{S}{ii}] doublet can be detected beyond 5 kpc.

\begin{figure*}
\centering
\includegraphics[width=.7\textwidth]{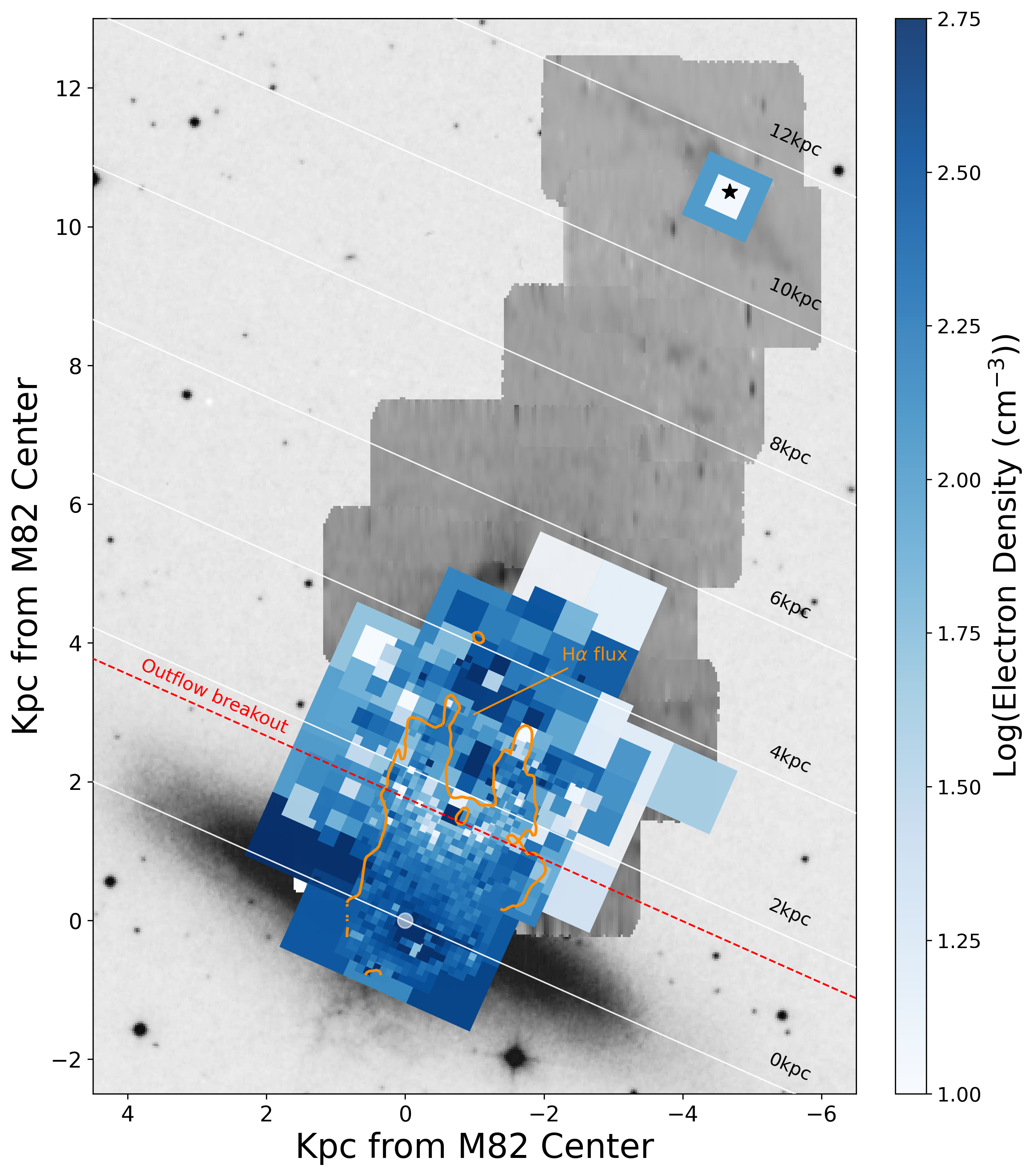}
\caption[Footprint of the binned apertures where density is inferred]{An electron density gradient map constructed using [\ion{S}{ii}]~$\lambda\lambda6717,6731$~\AA\AA\ measurements at multiple spatial resolutions (0.10, 0.25, 0.50, and 1.0 kpc), stacking the results with the highest-resolution data (0.10 kpc) on top and the lowest (1.0 kpc) on the bottom. We selected the smallest spatial binning in each region where the [\ion{S}{ii}]  S/N ratio exceeded 4. The gradient map is overlaid on a grayscale mosaic broad-band image of M82 for spatial reference. Near the disk, we observe a smooth decline in electron density. Further away from the disk, where the outflow breaks out, the density becomes more variable, with both low and high density regions distributed throughout the extended outflow. The orange contour traces the H$\alpha$ flux at a contour level of 5.5 $\times 10^{-16} \text{ erg/s/cm}^2$
 in the smoothed H$\alpha$ map, and the red dashed line highlights the outflow breakout radius. The comparison shows that the outflowing low-density region is spatially coincident with the brightest H$\alpha$ emission}.
\label{fig:density_grad_stacked}
\end{figure*}

\subsection{Constructing the Density Gradient Map}
\label{sec:density_gradient_creation}
After interpolating and normalizing all 19 GCMS fields onto a common spatial grid, we returned to fiber space to calculate electron densities. Since the [\ion{S}{ii}]~$\lambda\lambda$6717, 6731 doublet often has low S/N in individual fibers, we binned the spectra spatially to improve measurement fidelity. We defined a binning scheme that follows the geometry of the outflow. A baseline was drawn along the disk, and a perpendicular axis traced the outflow direction. Fibers were grouped azimuthally and radially away from the disk into bins at four spatial resolutions: 0.10, 0.25, 0.50, and 1.0 kpc. This multiscale binning approach allowed us to balance spatial detail and S/N coverage across the outflow. Figure~\ref{fig:density_grad_stacked} shows the footprint of these binned apertures, overlaid on the H$\alpha$ emission-line map.

To produce the density gradient map, we co-added the spectra from all fibers whose centers fell within each bin. Since a single bin may contain fibers from different fields taken on different nights, we processed each field independently before combining the results. This helped mitigate biases from variable observing conditions, instrument response, and sky subtraction quality, as the spectra are not absolutely flux calibrated. We fit the [\ion{S}{ii}] doublet using the continuum-subtracted spectra, following the procedure described in Section~\ref{sec:emission_line_fitting}. While the stellar continuum model was optimized for bluer wavelengths, we included a local linear continuum correction to improve the fit quality near the [\ion{S}{ii}] lines. The [S\,\textsc{ii}]~$\lambda\lambda6716,6731$ fluxes were used to compute electron densities using the \texttt{PyNeb} package \citep{pyneb}. Electron densities were derived from the line ratio $R \equiv I(6716)/I(6731)$ using the \texttt{getTemDen} routine applied to the \texttt{Atom('S',2)} object, assuming a fixed electron temperature of $T_e = 10^4$~K. The \([\ion{S}{ii}]\) ratio traces electron density because the two lines arise from closely spaced metastable levels with different critical densities. Increasing electron density changes the balance between radiative decay and collisional de-excitation differently for each transition. As a result, larger values of \(R\) correspond to lower densities, while smaller values correspond to higher densities as the individual transitions have different critical densities. The relation is strongly non-linear, so a modest change in the observed ratio can produce a large change in the inferred density. We adopted the atomic data implemented in our \texttt{PyNeb} installation for S$^{+}$, using the transition probabilities from \citet{Rynkun_Radziute_Gaigalas_Jonsson_2019} and the collision strengths from \citet{Tayal_Zatsarinny_2010}. Measurement uncertainties were propagated by recalculating electron densities for $R \pm \delta R$ and adopting the resulting range as the density uncertainty.

Densities were only calculated in bins that met both completeness and quality criteria: we required a minimum of 2 fibers for the 0.10 kpc bins, 10 fibers for 0.25 kpc, and 30 fibers for the 0.50 and 1.0 kpc bins. We further restricted the analysis to apertures where the [\ion{S}{ii}] ratio had S/N > 4 in individual fibers, prioritizing the highest-resolution bins whenever this criterion was met. These thresholds helped reduce noise and ensured that each derived density value reflected a statistically meaningful sample. Apertures that failed these cuts were excluded from the final map. We combined the results from all spatial resolutions to create a stacked density gradient map. In each region, the highest-resolution bin with reliable measurements was selected. Figure~\ref{fig:density_grad_stacked} displays this composite map, showing a smooth decline in electron density near the disk and increasing variability at larger distances—consistent with the outflow transitioning from a dense launch region to a more turbulent extended structure. In our filtered sample, the observed \([\ion{S}{ii}]\) ratios span \(R \approx 0.72\) to \(1.46\), corresponding to inferred densities from \(n_e \approx 2.3 \times 10^3 \text{ cm}^{-3}\) down to the low-density limit of the diagnostic. Ratios near \(R \approx 1.45\) (or $n_e \approx 30$~cm$^{-3}$) should therefore be interpreted as indicating an upper limit on density rather than a precise measurement

\subsection{Calculating Mass Outflow and Mass Outflow Rate Surface Density}
\label{sec:calculating_mass}
Before estimating the ionized gas mass, we corrected the observed H$\alpha$ fluxes for dust reddening using the Balmer decrement. We computed the intrinsic H$\gamma$/H$\beta$ ratio assuming Case~B recombination with $T_e = 10^4$~K and $n_e = 100~\mathrm{cm^{-3}}$, using hydrogen recombination emissivities from \texttt{PyNeb}'s \texttt{RecAtom} formalism (which defaults to Case~B) and the recombination-line tables of \citet{Storey_Hummer_1995}. We then used the \citet{1989_Cardelli_et_al} extinction law (CCM89; $R_V=3.1$) to convert the observed-to-theoretical decrement into a color excess $E(B-V)$ via \texttt{PyNeb}'s \texttt{RedCorr} class.

We adopted H$\gamma$/H$\beta$ rather than H$\alpha$/H$\beta$ because H$\gamma$ and H$\beta$ were observed simultaneously in the same instrumental configuration, reducing sensitivity to cross-configuration systematics. The resulting $E(B-V)$ values were subsequently applied to correct H$\alpha$ for extinction, and we note that residual systematic uncertainties may remain because H$\alpha$ is measured in a different spectral configuration. In highly extincted regions where H$\gamma$ is undetected or non-positive, we do not attempt a direct decrement-based estimate and instead adopt the treatment described in Section~\ref{sec:ebv_profiles}. Throughout this work we refer to this procedure as an extinction correction, i.e., a foreground-screen correction using an extinction law, appropriate for nebular emission-line fluxes.

We assume that the H$\alpha$ emission arises from hydrogen recombination under Case B recombination in ionized gas. Under this assumption, the H$\alpha$ luminosity and local electron density can be used to infer the total number of hydrogen atoms. The ionized gas mass in each distance bin is calculated using the following equation:
\begin{equation}\label{eq:mass}
M = \frac{1.36 m_H}{\gamma_{H\alpha} n_e} \cdot L_{H\alpha},
\end{equation}
here, 1.36 accounts for the contribution of helium to the total mass, $m_{H}$ is the mass of a hydrogen atom, $\gamma_{H\alpha}$ is the H$\alpha$ emissivity at $T_{e} = 10^4$ K ($\gamma_{H\alpha}$ = 3.56 × $10^{-25}$ erg cm$^3$ s$^{-1}$), $n_{e}$ is the electron density of each distance bin, and $L_{H\alpha}$ is the extinction-corrected H$\alpha$ luminosity. We calculate the mass-outflow-rate surface density using
\begin{equation}\label{eq:mass_outflow}
\dot{\Sigma}_{M,\mathrm{out}}
=
\frac{M\,v_{\mathrm{out}}}
     {\Delta R\,A_{\mathrm{sampled}}},
\end{equation}
where $M$ is the total ionized-gas mass within a given distance bin (Equation~\ref{eq:mass}), $v_{\mathrm{out}}$ is the characteristic outflow velocity, $\Delta R$ is the physical width of the bin, and $A_{\mathrm{sampled}}$ is the total projected area sampled by the apertures. For the velocity, we adopt v$_{\rm out} = 600~\mathrm{km~s^{-1}}$, consistent with the fiducial value used by \citet{2023ApJ...956..142X}. This value is derived from kinematic measurements of the warm ionized phase in M82’s outflow. This choice provides a representative velocity for the bulk flow of the ionized component, allowing for direct comparison with prior work. We note that the outflow velocity may vary with distance from the disk, as suggested by spatially resolved kinematic studies of M82 and other starburst-driven winds. If the characteristic velocity were to change systematically with radius, the inferred mass outflow rates would scale linearly with $v$. For example, allowing for a factor of $\sim$2 variation in velocity across the outflow would result in a corresponding factor of $\sim$2 change in the derived mass outflow rates. Such variations are comparable to, or smaller than, the combined uncertainties associated with the electron density measurements, extinction corrections, and geometric assumptions. As a result, while a radially varying velocity field may introduce systematic shifts in the normalization of the mass outflow rate profile, it does not qualitatively alter the radial trends or the main conclusions of this work. 

\section{Results}
\label{sec:results} 
\subsection{Density Gradient Map}
\label{sec:density_gradient_result}
The resulting master electron density map (Figure \ref{fig:density_grad_stacked}) reveals a smooth decline in electron density from the disk out to approximately 2 kpc, beyond which a V-shaped structure of low-density gas emerges, extending from $\sim$2–5 kpc. This feature coincides with the location of the H$\alpha$ bubble shown in Figure~\ref{fig:ha_map}. The H$\alpha$ emission has long-been spatially associated with the X-ray emission \citep{1998_shopbell, lehnert1999, 2004_Strickland_et_al, 2025_lopez_et_al} and these observations suggest that these H$\alpha$ bright regions are also associated with low $n_e$ gas.

\begin{figure*}
\centering
\includegraphics[width=1.0\textwidth]{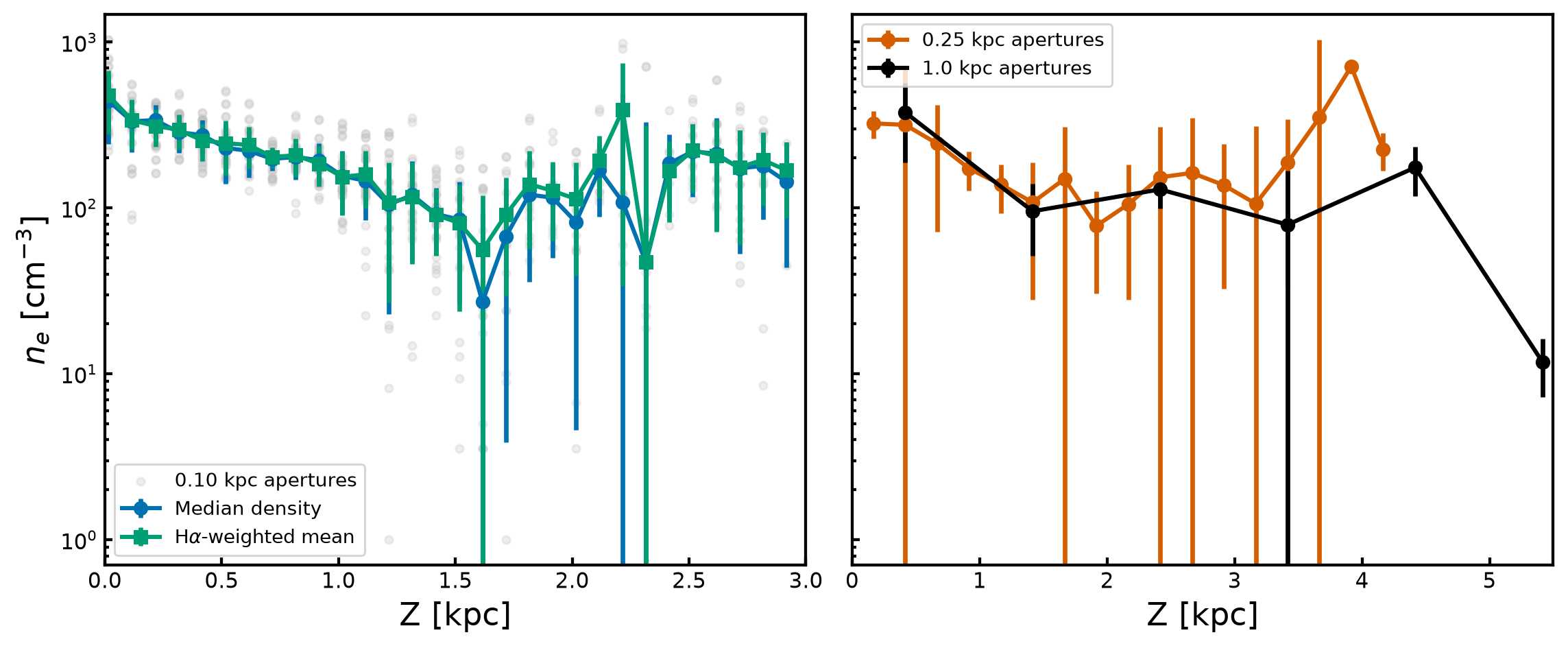}
\caption[Radial $n_e$ profiles]{Electron density as a function of projected vertical distance from the disk, $Z$. Each $Z$ bin contains apertures spanning a range of projected distances $R$ along the major-axis direction, within approximately $\pm1$~kpc of the minor axis. (Left) High-resolution (0.10~kpc) profile showing the median density (blue), the H$\alpha$-flux-weighted mean density (green), and individual aperture measurements (gray). The vertical error bars show the standard deviation of the electron-density measurements within each $Z$ bin. A decline is visible near the disk, with a dip at $\sim1.7$~kpc coincident with the inferred outflow-breakout region. (Right) The coarser-resolution profiles obtained with the 0.25 and 1.0~kpc apertures reveal less spatial structure but extend the electron-density measurements to $\sim5$~kpc above the disk.}
\label{fig:avg_ne}
\end{figure*}

Figure~\ref{fig:avg_ne} presents the electron density profiles as a function of projected vertical distance from the disk, which we denote as $Z$. Each $Z$ distance contains apertures at a range of distances from the minor axis, where we denote the distance from the minor axis as $R$. The figure shows results at three spatial resolutions: the 0.10~kpc apertures in the left panel and the coarser 0.25 and 1.0~kpc apertures in the right panel. In the left panel gray points are individual $n_{e}$ measurements, and blue points are the median electron density of all points at a given $Z$. The green points indicate the H$\alpha$-flux-weighted mean electron density at a given $Z$,  calculated as
\begin{equation}
\left\langle n_e \right\rangle_{\mathrm{H}\alpha}
=
\frac{\sum F_{\mathrm{H}\alpha} n_e}
     {\sum F_{\mathrm{H}\alpha}},
\end{equation}
where $F_{\mathrm{H}\alpha}$ is the H$\alpha$ flux measured in each aperture and the sum extends over all apertures at a given $Z$. This weighting gives greater influence to apertures with stronger H$\alpha$ emission and therefore characterizes the density of the gas contributing most strongly to the observed H$\alpha$ flux. Both the median and H$\alpha$-flux-weighted means have very similar values and $Z$-profiles.

\begin{figure*}
\centering
\includegraphics[width=1.0\textwidth]{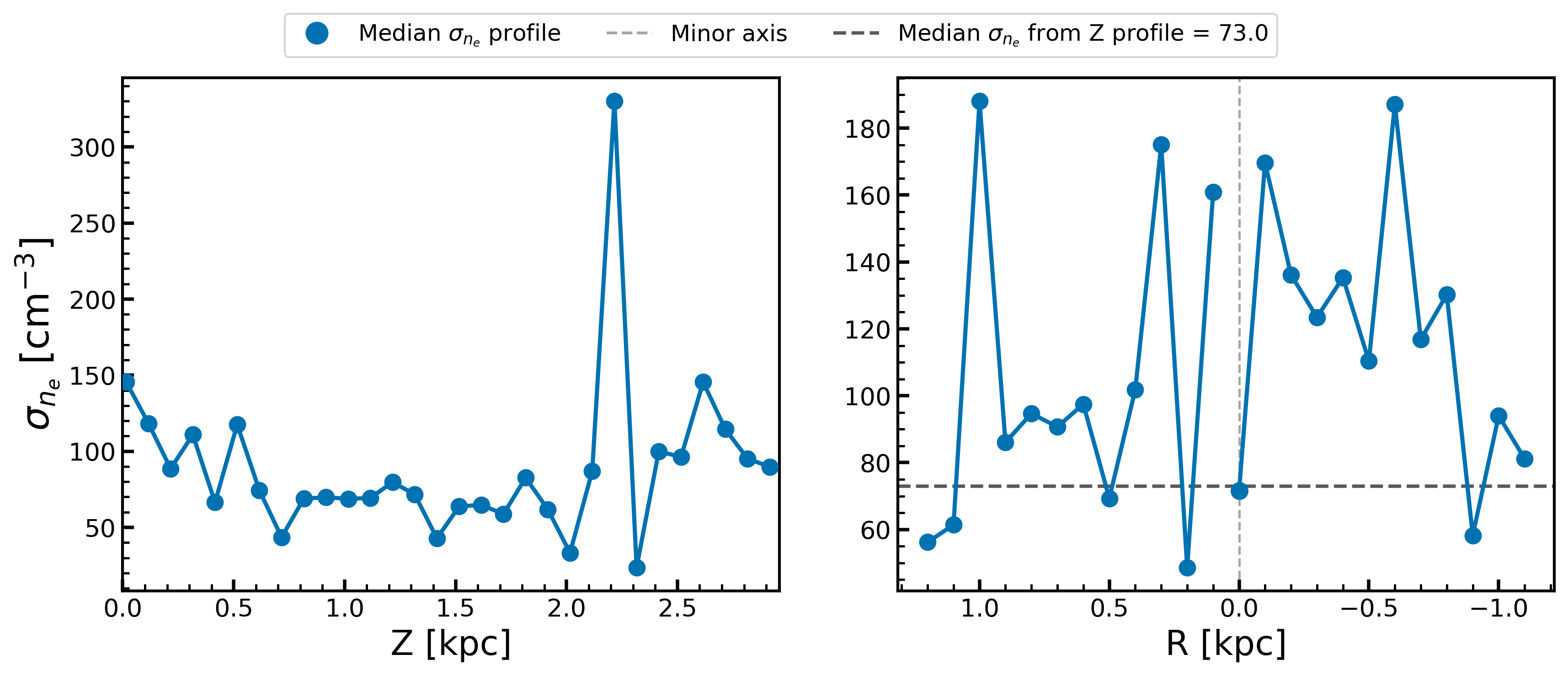}
\caption[Dispersion in Z and R]{Dispersion in electron density, $\sigma_{n_e}$, for the 0.10 kpc apertures as a function of projected distance from the major axis (Z, left) and projected distance from the minor axis (R, right). In the Z profile (left panel), the spread in density is large near the base of the outflow, decreases through the inner $\sim$1--1.5 kpc, and rises again at larger heights, with a pronounced peak near Z $\sim$ 2.2--2.3 kpc. In the R profile, the vertical dashed line marks the projected minor axis and the horizontal dashed line shows the median $\sigma_{n_e}$ from the Z profile, excluding the outlying bins near Z = 0 and Z $\sim$ 2.3 kpc. The comparison shows that the transverse density structure is not only asymmetric across the minor axis, but also exhibits substantial bin-to-bin variation. The warm ionized gas becomes increasingly heterogeneous both with height and across the outflow.}
\label{fig:density_dispersion}
\end{figure*}

The dispersion in these individual values—quantified by the standard deviation error bars and highlighted further in the left panel of Figure ~\ref{fig:density_dispersion}—is remarkably small in several regions, especially out to $\sim$1.5 kpc. The median trend shows a steady decline in density with increasing distance from the disk until $\sim$1.7 kpc, where the outflow appears to break out of the disk and the density begins to rise. Although the higher-resolution profile resolves this turnover clearly, the coarser resolutions shown on the right panel do not capture this feature but enable us to trace the outflow structure out to larger distances, revealing an increase in average density. The apparently high 0.25 kpc point near $Z \sim 4$ kpc warrants caution, but it is not set by a single anomalous aperture. In the binned profile, this point is determined by a two region-average measurement with an inferred density of $708^{+763}_{-404}$ and $718^{+840}_{-424}~\mathrm{cm}^{-3}$, yielding a small formal  scatter ($\sigma \approx 6.9~\mathrm{cm}^{-3}$) that is largely hidden by the marker on the logarithmic scale. We note, however, that the two contributing measurements still carry substantial individual uncertainties, so the plotted error bar reflects the scatter within the bin rather than the full uncertainty on the densities themselves.

\begin{figure*}
\centering
\includegraphics[width=0.5\textwidth]{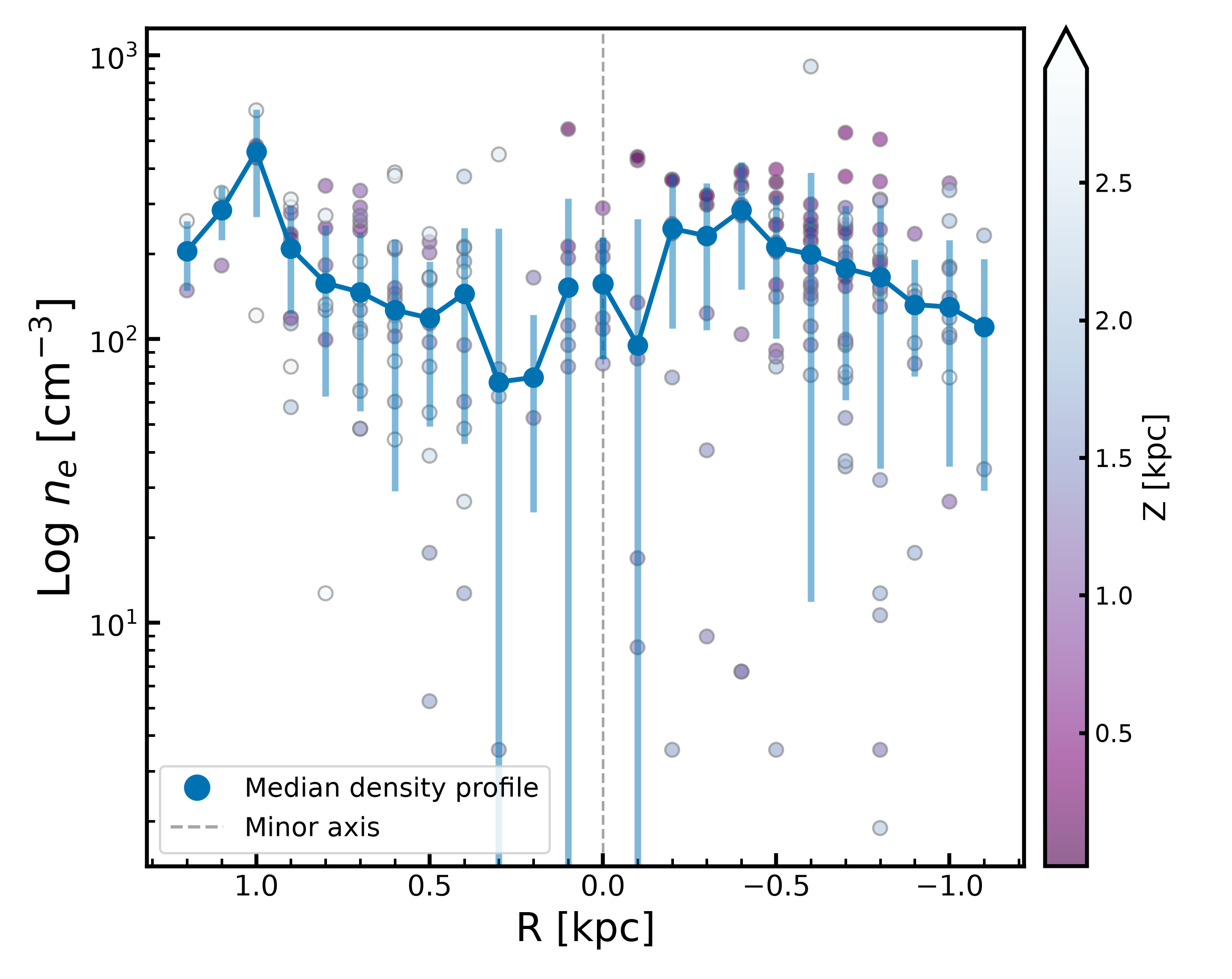}
\caption[Radial ne profiles (R)]{Electron density as a function of projected distance from the minor axis, R, for the 0.10 kpc apertures. Colored points show the individual aperture measurements, with the color scale indicating projected distance from the major axis, Z. The solid curve show the median density profile at each individual R, while the vertical dashed line marks the projected minor axis. Individual R bins contain a mixture of Z values, indicating that the transverse density structure is not simply a re-expression of the vertical density gradient.}
\label{fig:r_vs_ne}
\end{figure*}

Figure~\ref{fig:r_vs_ne} shows the median electron density as a function of projected distance from the minor axis, R, for the 0.10 kpc apertures. The color corresponds to the Z-height off of the disk. A positive R corresponds to east of the central point, while negative values correspond to the west. Along the positive side of the minor axis, the median density initially decreases before increasing at larger radii. Along the negative side, the density initially decreases and rises at intermediate radii before then declining again. Compared to the median electron density profile as a function of Z, the dispersion in these individual values (further highlighted in the right panel of Figure ~\ref{fig:density_dispersion}) are larger, being as large as $\sim$130 $\text{cm}^{-3}$.

\subsection{Impact of Dust Extinction Correction}
\label{sec:ebv_profiles}
\begin{figure*}
\centering
\includegraphics[width=1.0\textwidth]{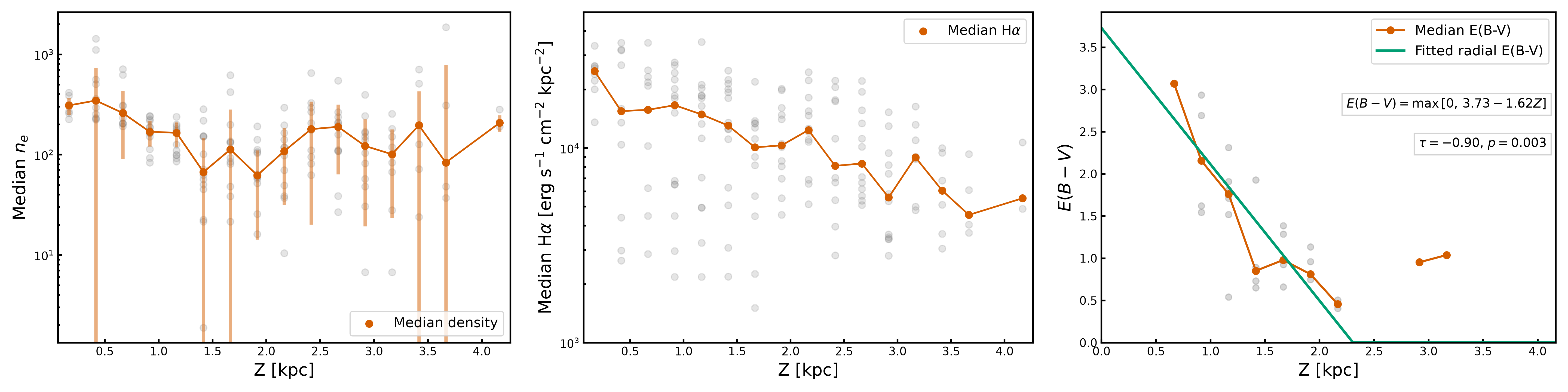}
\caption[Radial profiles of quantities used in the mass estimates]{The radial profiles of the key quantities used to infer the ionized-gas mass from the 0.25~kpc apertures. (Left) Electron density decreases smoothly out to $\sim1.5$~kpc before rising at larger distances. (Middle) The observed, uncorrected H$\alpha$ surface brightness declines steadily with radius, tracing the fading ionized emission. (Right) The individual direct Balmer-decrement measurements are shown in gray, while the orange points show the median $E(B-V)$ in each radial bin. The green line shows the fitted $Z$-dependent attenuation relation, $E(B-V)=\max[0,\,3.73-1.62Z]$, derived from the observed inner profile. The fitted relation is capped at zero to prevent unphysical negative attenuation and exhibits a significant negative monotonic trend ($\tau=-0.90$, $p=0.003$). Together, these radial trends determine the inferred mass profile and illustrate its sensitivity to the adopted extinction treatment.}
\label{fig:mass_components}
\end{figure*}

Before examining the mass profiles, we first consider the radial distribution of $E(B-V)$ values, which directly influence the extinction corrections applied to the H$\alpha$ luminosities. As shown in Figure \ref{fig:mass_components} (right panel), $E(B-V)$ is highest in the inner radii and decreases steadily with distance from the disk. We fit a linear trend between $E(B-V)$ and the  $Z$-distance from the galaxy to be 
\begin{equation}
E(B-V) =
(3.73 \pm 0.40)
-
(1.62 \pm 0.27)
\left(\frac{Z}{1\,\mathrm{kpc}}\right),
\label{eq:ebv-z}
\end{equation}
 which provides an estimate on the radial variation of the dust attenuation in the outflow, with $1\sigma$ uncertainties on the fit coefficients. The fitted relation is capped at zero to prevent unphysical negative attenuation, and exhibits a significant negative linear trend (with a Kendall's $\tau$ significance test of $\tau=-0.90$, $p=0.003$). However, at larger radii, the H$\gamma$ line is frequently undetected or falls below our adopted  S/N threshold, preventing reliable measurements of $E(B-V)$. In these cases, we adopt the median $E(B-V)$ of the full sample ($\sim$1.009) to correct the H$\alpha$ flux. This distinction between directly measured and assumed extinction values is important for interpreting the subsequent mass estimates.

\subsection{Mass Outflow and Mass Outflow Rate}
\label{sec:mass_plots}
\begin{figure*}
\centering
\includegraphics[width=1.0\textwidth]{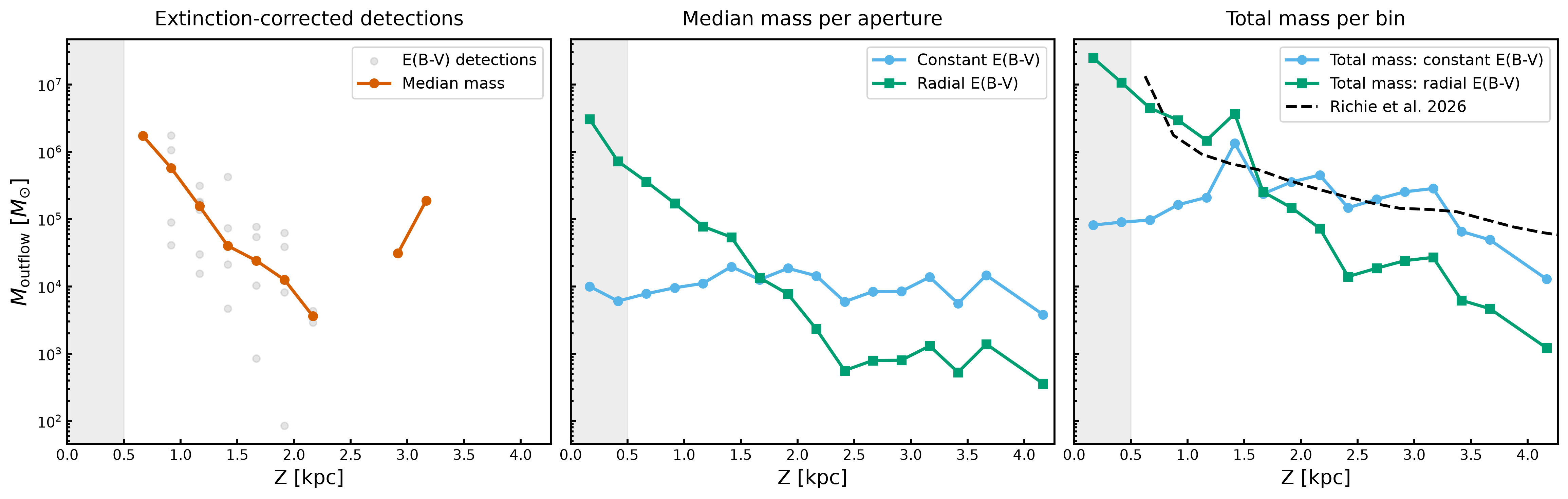}
\caption[Radial ionized-gas mass profiles]{The ionized-gas mass profile as a function of projected vertical distance from the disk for the 0.25~kpc apertures. (Left) The median mass profile derived using only apertures with valid $E(B-V)$ measurements (orange). Light-gray points show the individual aperture masses contributing to each distance bin. (Middle) Median mass per aperture obtained using two treatments for apertures without Balmer-decrement detections. The blue profile assigns these apertures the median measured attenuation, $E(B-V)=1.009$, whereas the green profile assigns values from the fitted radial relation shown in Figure~\ref{fig:mass_components}. (Right) The total ionized-gas mass in each distance bin under the same uniformly applied constant (blue) and radially varying (green) extinction prescriptions. The black dashed curve shows the simulated mass profile from \cite{Richie_2026}. The gray shaded region at $Z<0.5$~kpc marks the inner outflow, where dust attenuation is strongest and the inferred masses are especially uncertain. Comparison of the three panels demonstrates that the inferred mass profile depends strongly on the treatment of apertures without direct extinction measurements.}
\label{fig:mass_density}
\end{figure*}

Figure \ref{fig:mass_density} presents the median mass outflow profile as a function of radial distance from the disk using the 0.25 kpc-sized apertures. Before discussing the mass itself, it is useful to summarize the radial behavior of the key quantities that drive the mass calculation, as shown in Figure \ref{fig:mass_components}. As previously mentioned, the electron density declines smoothly before rising at larger distances, the observed, uncorrected H$\alpha$ surface brightness steadily decreases with radius as the ionized emission fades, and the dust attenuation $E(B-V)$ is highest near the disk and decreases outward. Light gray points denote all individual data points within each distance bin. 

The left panel of Figure~\ref{fig:mass_density} shows the median mass per 0.25~kpc bin for the regions with a measured $E(B-V)$. We do not have sufficient S/N to measure $E(B-V)$ throughout the entire wind. Therefore, we make two simplifying assumptions for the dust in the outflow: a constant $E(B-V)$ and a $E(B-V)$ that varies with $Z$ (\autoref{eq:ebv-z}). These two assumptions bracket the impact of dust inferred from these observations. The middle panel of Figure~\ref{fig:mass_density} shows these median mass estimates, assuming a constant $E(B-V)$ (blue points) and a $Z$-dependent $E(B-V)$ (green points). The right panel shows an estimate of the summed total mass of all the apertures at a single $Z$, using the same two $E(B-V)$ assumptions. In both cases, the total mass is largest near the disk and decreases as the outflow extends away from the disk. The two attenuation assumptions are quite similar in the inner 1.5~kpc, but the mass estimated with the $Z$-dependent $E(B-V)$ relation decreases more steeply as the dust attenuation approaches zero beyond 2~kpc. For comparison, the black dashed curve marks the cool ($<2\times10^4$~K) ionized outflowing gas, a combination of wind material and entrained ISM from the simulation of \citet{Richie_2026} (their M82 analogue model), which closely resembles the total inferred ionized mass curve.

The profiles in Figure~\ref{fig:mass_density} show that the absolute mass scale depends strongly on the adopted extinction treatment. The large difference between the detections-only and the assumed constant $E(B-V)$ curves demonstrates that the total inferred mass is substantially more uncertain where direct Balmer-decrement measurements are unavailable. We therefore interpret the detections-only curve (left panel of Figure~\ref{fig:mass_density}) as the directly constrained estimate, while the the assumed constant $E(B-V)$ curve (middle and right panels of Figure~\ref{fig:mass_density}) provides an assumption-dependent estimate of the full mass budget.

\begin{figure}
\centering
\includegraphics[width=.49\textwidth]{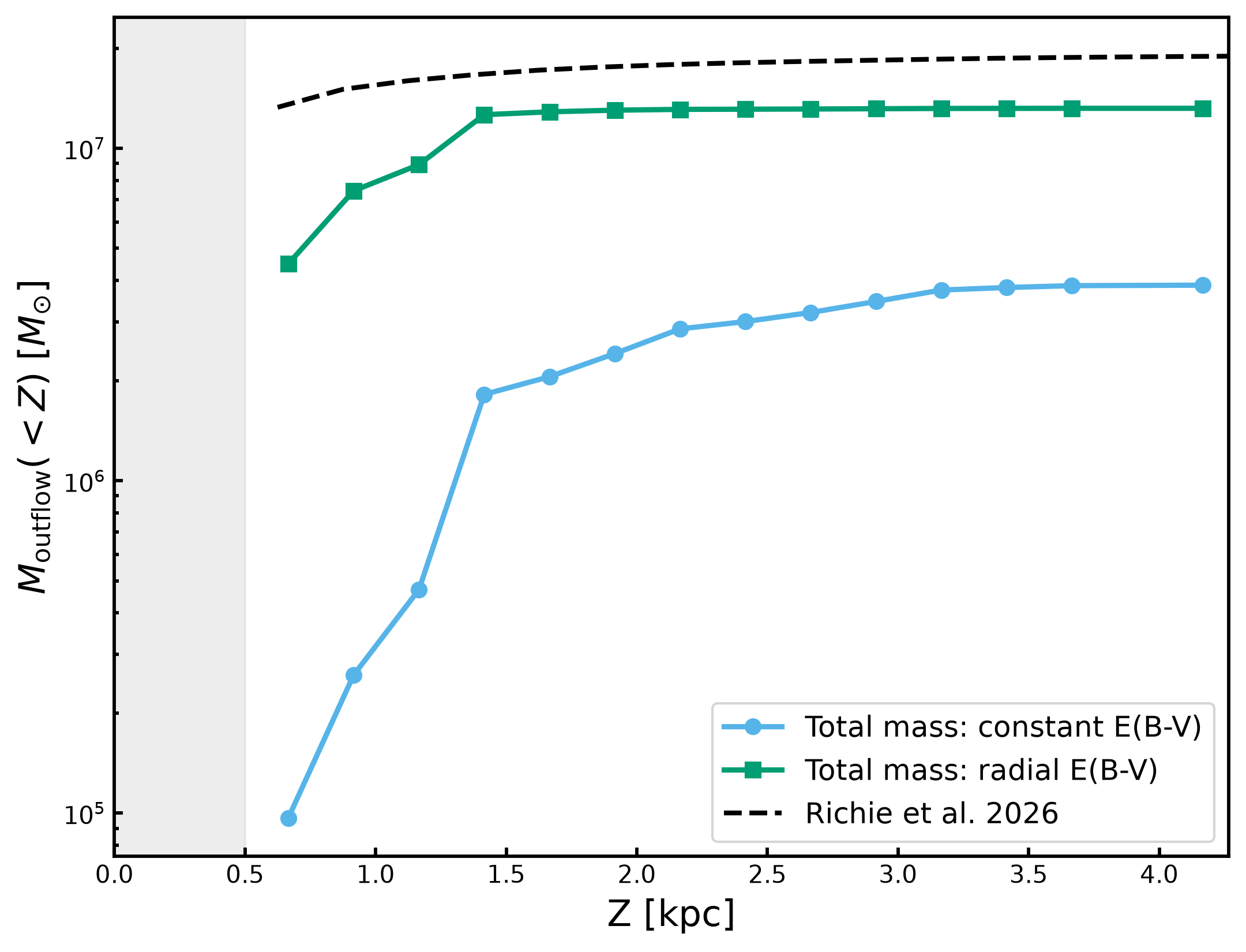}
\caption[Cumulative ionized-gas mass profile]{The cumulative ionized-gas mass as a function of projected vertical distance from the disk. The blue profile uses the constant-extinction prescription, in which apertures without a valid Balmer-decrement measurement are assigned the median measured value, $E(B-V)=1.009$. The green profile instead assigns those apertures values from the fitted radial $E(B-V)$ relation. The cumulative summation begins at $Z=0.5$~kpc to reduce the influence of the highly attenuated central region and facilitate comparison with the simulation. The black dashed curve shows the cumulative simulated mass profile from \cite{Richie_2026} The shaded region at $Z<0.5$~kpc marks the inner outflow, where dust attenuation is strongest and the inferred masses are especially uncertain.}
\label{fig:cumulative_mass}
\end{figure}

Figure \ref{fig:cumulative_mass} shows the cumulative mass profile. The blue curve sums all bins at a given $Z$ to provide an estimate of the total mass. We use the same two attenuation assumptions as above: a constant $E(B-V)$ (blue) and a $Z$-dependent $E(B-V)$ (green).  In both profiles, the total mass exhibits a sharp initial rise before leveling off at $\approx4\times10^6$~M$_\odot$ (constant $E(B-V)$) or  $\approx1.3\times10^{7}~M_\odot$ ($Z$-dependent $E(B-V)$. From these two profiles, we estimate that $\sim$1\% of M82’s total gas mass  \citep[$\sim10^{9} M_\odot$; ][]{2002_walter_et_al} is entrained in the warm ionized outflow. The black curve shows the cumulative mass profile from \citet{Richie_2026}. Although the normalization of the simulated profile is larger in the innermost region, the  mass growth (slope of the curve) is extremely similar to our total mass profile, indicating that the offset may simply be due to uncertain attenuation in the inner kpc.

\begin{figure}
\centering
\includegraphics[width=.50\textwidth]{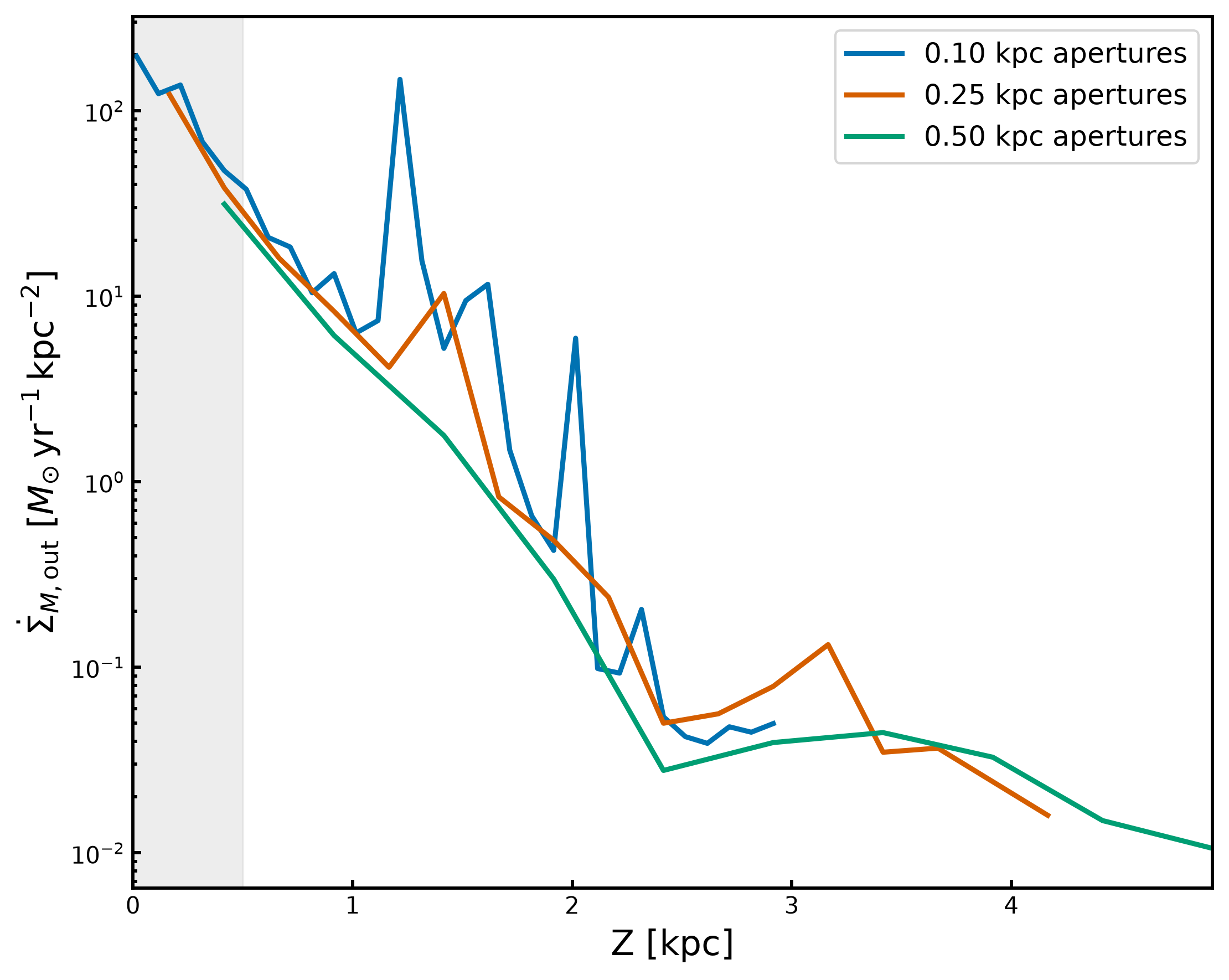}
\caption[Mass-outflow-rate surface-density profiles]{Estimated mass-outflow-rate surface density as a function of projected vertical distance from the disk for the 0.10~kpc (blue), 0.25~kpc (orange), and 0.50~kpc (green) apertures. For all three profiles, the fitted radial attenuation relation (Equation~\ref{eq:ebv-z}) is applied uniformly to every aperture. The shaded region at $Z<0.5$~kpc marks the inner outflow, where dust attenuation is strongest and the inferred values are especially uncertain. The profiles generally decline with increasing $Z$.}
\label{fig:mass_outflow_rate}
\end{figure}

Figure~\ref{fig:mass_outflow_rate} shows the mass-outflow-rate surface-density profiles calculated using Equation \ref{eq:mass_outflow}, featuring a constant outflow velocity of 600~km~s$^{-1}$ and aperture sizes of 0.10~kpc (blue), 0.25~kpc (orange), and 0.50~kpc (green). These profiles use the radially varying $E(B-V)$ treatment and therefore carry substantial systematic uncertainty. All three profiles have large outflowing mass flux in the inner portion and smoothly decline with $Z$ along a $\dot{\Sigma}_{\rm M, out} \propto e^{Z/h_z}$ where we fit scale heights $h_z \sim 300-700$~pc, in excellent agreement with previous studies \citep{2015_leroy}. All three curves follow a similar trend and normalization. The 0.5~kpc bins are slightly below the smaller bins, possibly reflecting the dilution of massive regions with low surface brightness regions in the larger apertures.

\section{Discussion}
\label{sec:discussion}

\subsection{Physical Interpretation and Limitations of Electron Density Gradient Map}
\label{sec:density_discussion}
\subsubsection{Structure and Trends of Gradient Map}
Here we examine the structure, trends, and limitations of the electron density gradient map shown in Figure \ref{fig:density_grad_stacked}. In the inner radii, the electron density decreases smoothly, likely reflecting a decline in the thermal pressure through the inner disk. The density minimum may mark the spatial location where this wind breaks out of the thick disk, allowing the hot wind fluid to escape into the low pressure inner CGM.  A prominent V-shaped low-density feature emerges, accompanied by apertures of both low and high density. This V-shaped structure may trace warm ionized material along interfaces between the hot wind and the CGM. This overall density trend is qualitatively consistent with a wind-blown bubble picture, in which a reverse shock thermalizes the wind and the resultant increased pressure drives swept-up material outward \citep{Weaver_et_al_1977}. Figure \ref{fig:density_grad_stacked} includes an overlay of the H$\alpha$ contour on the density gradient map, which makes the spatial relationship between the density structure and the H$\alpha$ morphology more explicit. Interestingly, the V-shaped density structure aligns with the bright regions of M82’s well-known H$\alpha$ emission \citep{2004_Strickland_et_al}.

At 1.0 kpc resolution, we detect a single electron density measurement of $n_e \approx 106~\mathrm{cm}^{-3}$ in the aperture spatially coincident with the H$\alpha$ cap, located $\sim$11 kpc above the disk \citep{1999_Devine_&_Bally}. The origin of the cap remains unclear: it could trace ambient material interacting with the superwind, or material expelled in an earlier outflow episode. Since we do not have a direct metallicity measurement for this region, the present data do not allow us to discriminate between these scenarios. While the limited number of detections prevents us from drawing strong conclusions about the physical conditions in this feature, the fact that we are able to detect ionized gas at such large distances from the disk underscores the power of IFU observations for probing the outskirts of galactic winds.

These detections offer a glimpse into the extended structure of the outflow and motivate future IFU studies that can better map and quantify the physical conditions within the H$\alpha$ cap of M82. Lastly, in each radial bin in Figure \ref{fig:avg_ne}, we observe minimal dispersion in the individual density values out to $\sim$1.7 kpc. Although the observed median density profile varies only weakly within the inner $\sim$1.7 kpc, this should not be interpreted as evidence for a uniform distribution of warm ionized gas. Figure~\ref{fig:density_dispersion} shows the dispersion in the electron density values, $\sigma_{n_e}$, for the 0.10 kpc apertures as a function of projected distance from the major axis ($Z$) and projected distance from the minor axis ($R$). In the $Z$ profile, the spread in density is largest near the base of the outflow, decreases through the inner $\sim$1--1.5 kpc, and then rises again at larger heights, with a pronounced peak near $Z \sim 2.2$--2.3 kpc. The R profile likewise shows substantial bin-to-bin variation across the outflow, indicating that the gas remains heterogeneous not only with height above the disk but also across the flow.

A key limitation of our electron density gradient map arises from our reliance on the [\ion{S}{ii}]~$\lambda\lambda$6717, 6731 doublet because we cannot resolve the [\ion{O}{ii}]~$\lambda\lambda$3726, 3729 doublet. The [\ion{S}{ii}] lines are considerably fainter than the [\ion{O}{ii}], especially in the outer apertures of the outflow, which  contributes to our inability to achieve continuous spatial coverage from the disk out to the H$\alpha$ cap. While the [\ion{S}{ii}]-based electron density measurements are not directly corrected for dust attenuation, they trace only the warm ionized gas that is visible at optical wavelengths. Near the base of the outflow, where extinction is strongest, the detected [\ion{S}{ii}] emission may be biased toward less-obscured outer layers rather than the full depth of the flow. The incomplete extinction correction therefore adds uncertainty to the mass estimates, since $M$ depends on both the intrinsic H$\alpha$ flux and $n_e$.

\subsubsection{Comparing to Previous Studies}
\begin{figure}
\centering
\includegraphics[width=.49\textwidth]{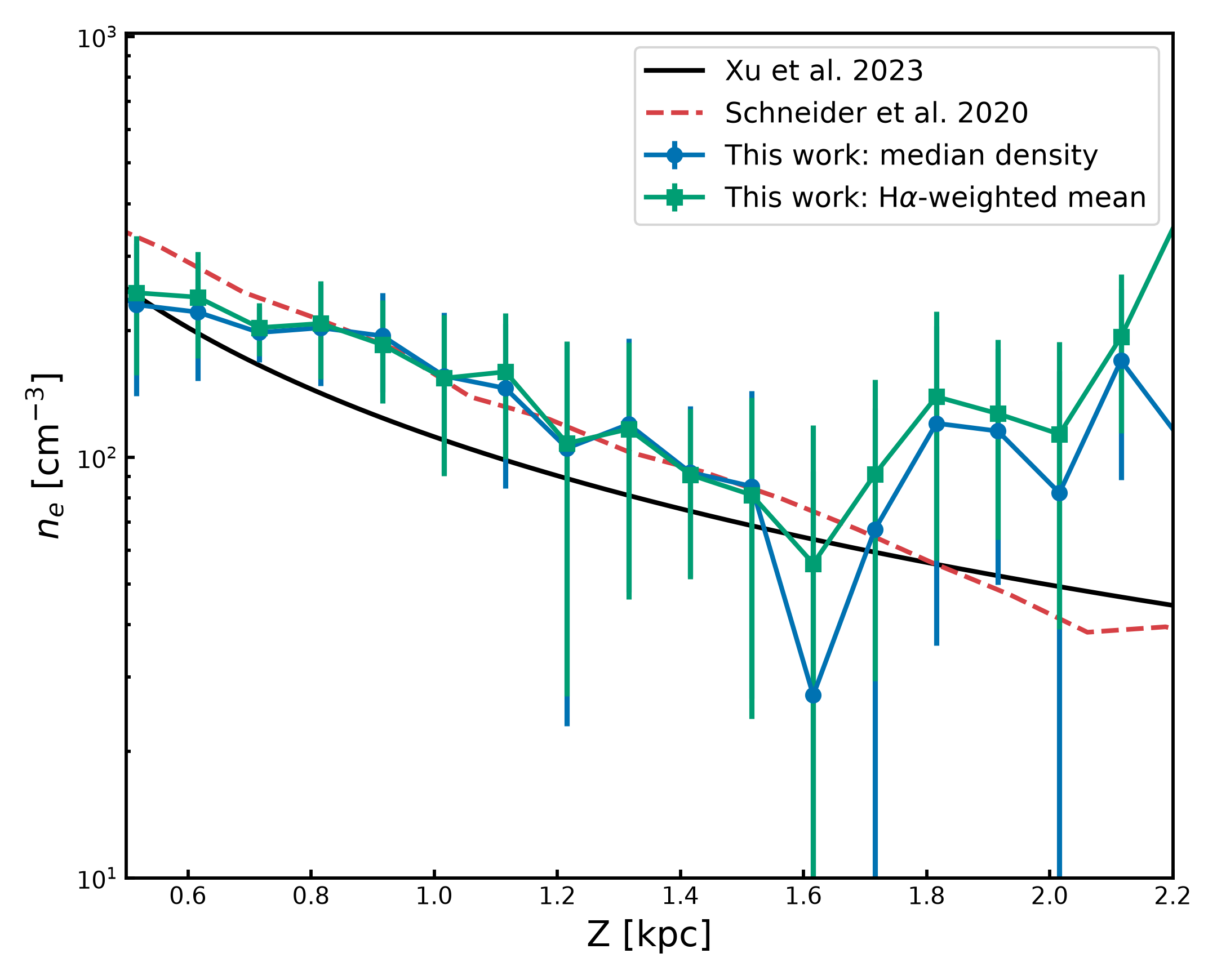}
\caption[Comparison of electron-density profiles]{Comparison of the electron-density profile inferred from our 0.10~kpc aperture measurements with the observational profile from \cite{2023ApJ...956..142X} and the simulated profile from \cite{2020ApJ...895...43S}. The blue points show the median electron density in each $Z$ bin, while the green squares show the H$\alpha$-flux-weighted mean density. Both profiles broadly follow the declining trends reported in previous studies to the turnover radius at $\sim1.7$~kpc, where the outflow breaks out of the disk and the electron density begins to rise-deviating from the declining profiles predicted by earlier work.}
\label{fig:avg_ne_past_studies}
\end{figure}

Here, we compare our inferred electron density measurements with past observations of M82 and with simulations of M82-like systems. Figure \ref{fig:avg_ne_past_studies} shows the average electron density profile derived from our 0.10 kpc resolution data, represented by the blue points. When compared to the observational results from \citet{2023ApJ...956..142X} (shown by the black curve), who also use the [\ion{S}{ii}]~$\lambda\lambda$6717, 6731 doublet as their density diagnostic, we find good agreement out to approximately 1.7 kpc. Beyond this radius, our measurements show a sudden dip in density followed by a rise, deviating from the smoother decline seen in their profile. One possible explanation for this discrepancy is that \citet{2023ApJ...956..142X} include data from both the northern and southern outflows of M82. Since the southern outflow has significantly different properties, their radial profile may reflect an average over different physical conditions than those probed in our data. We tested the origin of this discrepancy by extracting the density estimates from the approximate slits of \citet{2023ApJ...956..142X} and found that these distinct apertures produced electron densities within the uncertainties of our radial profile. This suggests that the large difference between our electron densities at $Z > 1.7$~kpc and \citet{2023ApJ...956..142X} likely arise from differences in the southern outflow. 

We compare our observed electron-density profile with the cool-gas density profile of the simulations from \citet{2020ApJ...895...43S}. These simulations define the cool phase as having a $T<2\times10^{4}$~K and include disk material entrained in, and interacting with, the hot outflow. This component provides a physically motivated comparison to the ionized gas traced by optical emission. However, these simulations select gas by temperature rather than emission-line properties. Consequently, the gas densities may not be directly equivalent to electron densities inferred from [\ion{S}{ii}]. We compare the densities with these differences in emission measure and simulation setup in mind. The inferred density profile in the inner outflow from these simulations is similar to our work, highlighting that the smooth inner flow that we infer aligns well with predictions. However, at larger radii, our measurements suggest that the radial density profile is not well described by a single power-law and instead varies significantly with radius. This discrepancy may indicate that the simulations do not fully capture the interaction between the outflow and the surrounding circumgalactic medium. Without a circumgalactic pressure, the outflow can more easily break out of pressure confinement and once it breaks out of the disk the outflow cannot experience the reverse shock. In that sense, the simulations may be missing an important source of confinement, in addition to simplifying the energy injection, mass-loading, and cooling processes relative to the real M82 outflow. 

\subsection{Mass Present in the Outflow}
\subsubsection{Mass Density and Accumulation}

Here, we discuss the distribution of mass inferred at each distance bin. As shown in Figure \ref{fig:mass_density}, most of the inferred ionized gas mass is concentrated within the inner $\sim$1.5 kpc, with structured variations out to $\sim$3 kpc and a decline at larger distances. We caution, however, that the inner profile is also the region most strongly affected by dust attenuation and where our observed extinction corrections are incomplete. In this regime, the optical emission lines may preferentially trace the less-obscured outer layers of the flow rather than its full depth, so the detailed radial structure of the mass profile near the disk should not be over-interpreted. Even with this caveat, the profile indicates that the bulk of the warm ionized mass is located relatively close to the disk, while the outer flow contributes comparatively little. The total mass in the outflow (left panel of Figure~\autoref{eq:mass_outflow}) smoothly declines with $Z$ regardless of the attenuation prescription. This drop is partially driven by geometric dilution, as there are fewer observed points further out into the outflow, but partially driven by the decreasing median H$\alpha$ flux further out in the outflow (middle panel of Figure~\ref{fig:mass_components}). 

The shape of the mass profiles in Figure \ref{fig:mass_density} is set by three components: electron density, H$\alpha$ luminosity, and $E(B-V)$ corrections (see Figure \ref{fig:mass_components}). Among these, the trends in H$\alpha$ luminosity and $E(B-V)$ largely mirror the decline in mass with radius, while the relatively flat or rising density profile alone cannot reproduce the observed drop. This indicates that the decrease in mass is primarily driven by declining H$\alpha$ luminosities and reduced dust attenuation at larger radii. The choice of dust attenuation therefore matters: the orange curve (valid detections only) highlights how sensitive mass estimates are to dust-corrected luminosities, while the blue curve (constant $E(B-V)$) underscores the uncertainty introduced when dust corrections cannot be directly constrained. In the middle panel of Figure \ref{fig:mass_density}, we also estimate the mass per 0.25~kpc bin assuming that the attenuation varies with distance from the disk according to the Equation~\ref{eq:ebv-z} (green curve). This provides an estimate on the impact of the attenuation on the mass per bin.  

The impact of these extinction corrections limits our ability to measure the true mass at larger radii, where H$\gamma$ is often undetected. The mass outflow flux profiles shown in Figure~\ref{fig:mass_outflow_rate} should be interpreted as assumption-dependent estimates rather than direct measurements. Since these profiles are derived from extinction-corrected masses, they inherit the substantial uncertainty associated with the treatment of apertures lacking reliable Balmer-decrement measurements. Moreover, since we do not have many E(B-V) detections beyond 2~kpc, even the radially varying E(B-V) estimate significantly relies on a small number of points. Even so, the three aperture sizes broadly suggest that the largest warm-ionized mass fluxes occur within the inner few kiloparsecs and decline at larger distances. At present, however, the extinction uncertainty is large enough that this trend should be regarded as suggestive rather than definitive, and further observations will be needed to determine whether the apparent decrease in $\dot{M}_{\rm out}$ with radius is physically robust.

Comparisons to the outflow simulations presented by \citet{2020ApJ...895...43S} and \citet{Richie_2026} largely agree with our observed cumulative mass profiles. In these simulations, most of the warm gas is found near the disk, and the mass outflow rate decreases with radius as warm gas is heated or cooled, accelerated, and mass-loaded into the hot wind. This theoretical picture aligns well with our observed cumulative warm-ionized mass profile, which rises rapidly within the inner $\sim$1--1.5~kpc and then begins to flatten (Figure~\ref{fig:cumulative_mass}), indicating that most of the observed warm ionized mass resides in the inner outflow. Although the normalization remains sensitive to the adopted extinction treatment, the cumulative profiles and the bin-to-bin mass trends in Figure \ref{fig:mass_density} suggest that the observed warm ionized mass in M82 is centrally concentrated, similar to that in the simulated outflows.

While the general shape of the cumulative mass profiles of the simulations and observations agree well, the overall structure in the simulated data is much smoother than the observations, especially when considering the density profiles presented in Figure \ref{fig:avg_ne_past_studies}. One possible explanation for this discrepancy is that energy injection in real galaxies is not continuous but instead proceeds in discrete, bursty episodes associated with clustered star formation. Observational evidence for such episodic injection has been reported in other star-forming galaxies, where multiple outflow events are traced by distinct absorption-line components in the UV \citep[e.g.,][]{2015_RiveraThorsen, Flury_2025}. In this scenario, material launched during earlier episodes may disperse, mix with other phases, or fall below detectability at larger radii, leading to a flattening of the cumulative mass profile even as the outflow continues to expand.

Non-uniform mass loading may also contribute to the observed behavior. While our spatially resolved emission-line maps allow us to trace variations in density and surface brightness across the outflow, they do not uniquely constrain the survival times or destruction mechanisms of individual warm gas structures. Processes such as cloud shredding, turbulent mixing, and phase transitions between ionized and hotter gas may reduce the observable mass of the warm ionized phase at large distances, even if total mass continues to be transported outward. The presence of low-ionization emission at small radii, combined with the decline in cumulative mass at larger distances, is qualitatively consistent with scenarios in which warm gas clouds are progressively disrupted as they propagate through the wind. Our results favor a picture in which episodic energy injection, non-uniform mass loading, and multiphase interactions play a central role in shaping the radial distribution of outflowing material. Future work combining spatially resolved kinematics, multi-phase diagnostics, and targeted comparisons to simulations will be essential for distinguishing between these possibilities.

\subsubsection{Limitations of Mass and Mass Outflow Rate Calculations}
Several limitations affect our ability to robustly quantify the outflowing mass. First, because M82 is observed nearly edge-on, we lack reliable velocity information along the minor axis. This prevents us from directly measuring mass outflow rates, which would allow for more quantitative comparisons with the literature. Instead, we adopted a representative velocity value from \citet{2023ApJ...956..142X} to estimate mass outflow rates. Second, the high dust content in M82 complicates extinction corrections. In many apertures, H$\gamma$ was not detected or had insufficient  S/N in the H$\gamma$/H$\beta$ ratio, forcing us to adopt simplified assumptions for $E(B-V)$ in order to estimate the full mass budget.  The comparison between the detections-only, constant $E(B-V)$, and linearly varying $E(B-V)$, treatments shows that this uncertainty is substantial, particularly near the base of the outflow and at larger radii where direct Balmer-decrement measurements are sparse. As a result, the absolute normalization of both the mass and mass outflow rate profiles should be regarded as highly uncertain, and even apparent radial structure in these profiles must be interpreted cautiously. 

\section{Conclusion}  

We present the first results from a 27-night GCMS campaign aimed at characterizing the spatial extent of M82’s northern galactic outflow. Using the [\ion{S}{ii}]~$\lambda\lambda$6717, 6731 emission lines, we derived an electron density map to estimate the mass content of the outflow and examined how this mass is distributed with radius. Our observations extend the resolved electron density gradient and mass profile of the outflow to distances roughly three times greater than previously reported.  

Our main findings are as follows:  

\begin{enumerate}  
    \item The electron density declines smoothly with height above the disk, but the profile does not follow a simple power law. The electron density is large near the disk, and declines until it reaches $\sim$1.7~kpc from the disk, at which point the density rises again. The electron density has a larger variation along the major axis (in the plane of the disk; right panel of Figure~\ref{fig:density_dispersion}) then along the minor axis (along the outflow; left panel of Figure \ref{fig:density_dispersion}). 

    \item The inferred density profile is shallower than predicted by simulations of M82-like systems. This discrepancy may indicate that simulated outflows are under-pressurized relative to M82’s, or that the simulations simplify energy injection, mass loading, and cooling processes compared to what is observed.  

    \item The inferred mass profile is concentrated within the inner $\sim$2.0~kpc, with structured variations out to $\sim$3~kpc and a decline at larger distances. Broadly, both the radial and cumulative mass profiles are consistent with recent simulation results from \citet{Richie_2026}, which likewise place most of the outflowing mass in the inner regions while predicting smoother radial trends than are seen in the data. We also find that the cumulative mass levels off beyond $\sim$1.5 kpc, suggesting that the majority of the outflowing ionized mass is concentrated within the inner apertures. 
    
    \item Estimates of the mass outflow rate, assuming v$_{\rm out}$ $= 600$ km s$^{-1}$ \citep{2023ApJ...956..142X}, peak within the inner kiloparsec and decline outward. This implies that much of the outflowing mass does not escape to large radii but instead remains confined within a few kiloparsecs of the disk.  
\end{enumerate}  

This work serves as Paper I in a series using our wide-field GCMS observations of M82. Future papers will explore additional characteristics of the outflow, including velocity structure, line broadening, metallicity, ionization conditions, and mass outflow rates, enabling direct comparisons with theoretical models and previous observational studies. More broadly, understanding the structure and composition of galactic outflows is key to uncovering how baryons are expelled from starburst nuclei, how this material evolves and interacts with the circumgalactic medium, and whether it is eventually recycled back into the galaxy to fuel future star formation.  

\section*{Acknowledgments}

Based on observations made with the Harlan J. Smith Telescope, owned by the University of Texas at Austin at the McDonald Observatory, Texas. The construction of George and Cynthia Mitchell Spectrograph was possible thanks to the generous support of the George and Cynthia Mitchell Foundation. We also thank the referee for their careful reading and constructive comments, which significantly improved the clarity and presentation of this manuscript.

\section*{Data Availability}

The data featured in this survey of the northern wind will be shared on reasonable request to the PI, Resherle Verna at resherle.verna@austin.utexas.edu



\bibliographystyle{mnras}
\bibliography{example} 








\bsp	
\label{lastpage}
\end{document}